%% file: aiptemplate.tex
\documentclass[%
 aip,
 amsmath,amssymb,
 reprint,%
]{revtex4-2} 

\usepackage{graphicx}
\usepackage{dcolumn}
\usepackage{bm}

\usepackage[table]{xcolor}
\usepackage[utf8]{inputenc}
\usepackage[T1]{fontenc}
\usepackage{mathptmx}
\usepackage{etoolbox}
\usepackage{subcaption}
\usepackage{stackengine}
\usepackage{caption}
\usepackage{makecell}
\usepackage{url}

\makeatletter

\def \autocolor {black}

\def\@email#1#2{%
 \endgroup
 \patchcmd{\titleblock@produce}
  {\frontmatter@RRAPformat}
  {\frontmatter@RRAPformat{\produce@RRAP{*#1\href{mailto:#2}{#2}}}\frontmatter@RRAPformat}
  {}{}
}
\makeatother
\begin{document}

\preprint{}

\title{Hydrodynamic scaling implosions with laser wavelength for inertial fusion energy}

\author{D.E.M. Barlow}
\affiliation{CEA, DIF, F-91297 Arpajon, France}
\affiliation{LULI, École Polytechnique, 91128 Palaiseau, France}

\author{M. Lafon}
\author{S. Laffite}
\affiliation{CEA, DAM, DIF, F-91297 Arpajon, France}

\author{P.E. Masson-Laborde}
\author{L. Masse}
\affiliation{CEA, DAM, DIF, F-91297 Arpajon, France}
\affiliation{Université Paris-Saclay, CEA, LMCE, 91680 Bruyères-le-Châtel, France}

\author{A. Casner}
\affiliation{CEA, DAM, DIF, F-91297 Arpajon, France}
\affiliation{Université Paris-Saclay, CEA, LMCE, 91680 Bruyères-le-Châtel, France}
\affiliation{CEA, CESTA, F-33114 Le Barp, France}

\author{X. Ribeyre}
\affiliation{CEA, CESTA, F-33114 Le Barp, France}

\author{A. Cola\"{i}tis}
\affiliation{LLE, University of Rochester, Rochester, New York 14623-1299, USA}

\author{D. Viala}
\affiliation{LULI, École Polytechnique, 91128 Palaiseau, France}

\author{F.P. Condamine}
\author{H. Chesneau}
\author{H. Besaucèle}
\affiliation{GenF, 2 Avenue Gay Lussac, 78990 Elancourt, France}

\author{S. Le Pape}
\affiliation{LULI, École Polytechnique, 91128 Palaiseau, France}

\email{Duncan.Barlow@polytechnique.edu}

\date{\today}

\begin{abstract}
Two central topics of inertial fusion, the coupling of energy to the target and the hydrodynamics of implosions will be re-examined with a new methodology. Laser-plasma ($I \lambda^2$) and hydrodynamic (adiabat, IFAR, pressure, velocity) scaling terms are combined to create a theory of wavelength scaling implosions. By systematic variation of the scaling terms it is deduced that shorter wavelengths mitigate laser-plasma instabilities (LPI) enabling mitigation of hydrodynamic instabilities via smaller aspect ratio targets and less shape deformation via lower convergence. These are the three greatest physics challenges to achieving inertial fusion energy. To demonstrate this an example is selected scaling an implosion from 351 nm to 527 nm. In order to achieve the same average ablation between the two implosions the laser-plasma scaling term ($I \lambda^2$) increases by a factor 1.9x. It is possible to offset this by using a larger thinner target that can be accelerated to the same velocity with lower pressure in which case the hydrodynamic stability ($S = 6 \alpha ^{1.1} / \mathrm{IFAR} $) of the target drops by a factor 0.5x. In each case the ideal 1D gain is reduced by $>15\%$ and the experimental yield would likely be significantly lower due to an increase in unmodeled degradations caused by lower stability. Increasing the scale of the laser facility and implosion can help to improve performance through increased areal density but is fundamentally limited and does not mitigate underlying issues with stability.
\end{abstract}


\maketitle
\def\stackalignment{l}

Copyright 2026 Author(s). This article is distributed under a Creative Commons Attribution-NonCommercial 4.0 International (CC BY-NC) License. \url{https://creativecommons.org/licenses/by-nc/4.0/}

\subsection{Introduction}

The achievement of controlled thermonuclear ignition in 2021 \cite{abu2022lawson} has reinvigorated research and investment in inertial fusion energy (IFE) \cite{batani2023future,callahan2024prospectus,ribeyre2025perspectives} with growing focus on the choice of technologies for the next generation of laser fusion facilities. The selection of laser wavelength will determine implosion performance \cite{schmitt2023importance} with large impact for reactor design \cite{ribeyre2025perspectives} and laser systems. Two central topics of inertial fusion, the coupling of energy to the target and the hydrodynamics of implosions will be re-examined to create a theory of wavelength scaling implosions and investigate its implications for the design of future laser fusion facilities.


Inertial fusion relies on the inertia of an imploding capsule to create the conditions and confine thermonuclear fusion reactions \cite{nuckolls1972laser,atzeni2004physics}. Deuterium-Tritium (DT) has the largest reaction cross section at the lowest energies and so is a common choice for the fuel. For laser driven fusion, the millimeter scale spherical capsule is cryogenically frozen with a gaseous DT core surrounded by tens to hundreds of microns of solid DT and an ablator made of CH plastic. The outer surface is illuminated, ablating material which expands outwards pushing the remaining capsule inwards. This implosion stores kinetic energy in the solid shell. As the pressure builds in the gaseous region at the center, kinetic energy is transferred to internal energy and the hotspot is formed. This hotspot must have sufficient temperature and areal density for ignition to occur \cite{lawson1957some}. Areal density ($\rho R$) is density integrated radially and is key to determining the stopping distance of fusion products. It is the deposition of their energy which creates the chain reaction required for nuclear burn and fusion energy gain. Gain is a ratio of fusion energy released to laser energy incident $G=E_f/E_L$ and is a central criteria for determining the viability of a fusion reaction to power a reactor, with $G \gtrsim 50$ given as an approximate requirement \cite{ribeyre2025perspectives}.

Ignition was achieved via the method of indirect drive \cite{lindl1995development,miller2004national,miquel2016laser,zheng2016laser} at the National Ignition Facility whereby a gold hohlraum is used to convert laser light into x-rays that are incident on the capsule. The conversion process is inefficient with $\sim 10\%$ of laser energy coupled to the capsule. This is a limiting factor for fusion gain but despite this, many of the largest laser facilities \cite{miller2004national,miquel2016laser,zheng2016laser} were built for indirect drive as it offers benefits to ablation pressure, and illumination uniformity, which currently roughly match in scaled performance the benefit of improved laser-capsule coupling of direct drive \cite{gopalaswamy2024demonstration}.

For direct drive, the lasers illuminate the capsule surface \cite{craxton2015direct}. This will be the main focus of this investigation as due to higher potential gain and improvements in laser technologies, it is thought to be the most promising route to fusion energy \cite{batani2023future,callahan2024prospectus,ribeyre2025perspectives}. Laser-target coupling, ablation pressure and illumination uniformity have been highlighted as important parameters for implosion performance, this is due to their connection to leading  degradations of performance which are, implosion shape, hydrodynamic instabilities, and laser-plasma instabilities (LPI). These degradations don't just determine performance but through our mitigation techniques also determine the implosion design (target structure and laser pulse shape) which is why they must be considered in detail when comparing implosions.

Implosion shape deviations from spherical lead to a reduction in energy transfer to the hotspot and reduced confinement. In theory, the leading cause of illumination non-uniformity is the beam configuration, both the shape of the beam spots and their arrangement around the target \cite{murakami2017optimization}. However, in experiments, target offset and laser system errors can significantly exceed the inherent geometric limits \cite{murakami2017optimization,colaitis2022prl,viala2024comparison} increasing the RMS of intensity from $\sim 0.5 \%$ up to $\sim 2\%$ at the OMEGA facility \cite{boehly1997omega}. In addition, implosions with higher convergence suffer greater shape deformation \cite{olson2016first,zylstra2018variable,paddock2020one,gopalaswamy2021using}. Convergence ratio ($CR=R_i/R_{HS}$) is a measure of the final hotspot radius ($R_{HS}$, where the hotspot is defined as the region with $T_{ion} > 1/6$ the central ion temperature) relative to the initial radius of the gas region ($R_{i}$). Minimizing illumination RMS and implosion convergence ratio are key to mitigate shape deformations.

Hydrodynamic instabilities are closely linked to shape often via Rayleigh-Taylor instabilities forming around perturbations. In addition they can be seeded due to target defects \cite{shah2024persistent} and small scale laser perturbations \cite{gardner1991numerical,pawley1997measurements}. Hydrodynamic instabilities are often seeded in the early stages of the implosion but grow throughout. They primarily degrade the implosion performance by rupturing the shell or mixing ablator residue into the hotspot. They can be mitigated through the use of the target in-flight aspect ratio (IFAR), and adiabat. We define $\mathrm{IFAR} = R/ \Delta R$ as the dynamic ratio of target radius (R) to its thickness ($\Delta R$, where the shell is defined as the material with density $> 1.0 \mathrm{g/cm^3}$). Adiabat ($\alpha$) is a measure of the heat energy in the target compared to its Fermi degenerate state (isentrope parameter \cite{atzeni2004physics}). We normally refer to the adiabat of the unablated deuterium-tritium fuel inflight. Increasing the adiabat improves stability but also reduces the compressibility of the target, reducing ideal performance. The adiabat is controlled through the laser pulse timing and power, often called the pulse shape or profile, which creates shocks and rarefactions that introduce entropy into the initially cryogenically, degenerate target. The stability factor, $S = 6 \alpha ^{1.1} / \mathrm{IFAR} $, has proven to be useful in predicting the hydrodynamic stability of experiments \cite{goncharov2014improving,lees2023understanding}. At the OMEGA laser facility implosions are unstable with S<0.8, meta-stable with 0.8<S<2.4 and S>2.4 are stable. Of the three, the stable implosion performance most closely matches isotropic simulations. However, the highest performing implosions are carried out in the meta-stable regime where degradations due to hydrodynamic instabilities are balanced against greater compressive efficiency \cite{goncharov2014improving,lees2023understanding}.

For inertial fusion, the laser-plasma instabilities (LPI) of interest are a variety of three-wave phenomena that occur in the ablation plasma \cite{froula2012laser,michel2023introduction}. They have two key impacts on the implosion, reducing inverse bremsstrahlung absorption and generating high energy particles which can deposit energy in the target increasing the adiabat. Two important LPI for laser fusion energy are: Cross beam energy transfer (CBET), a resonance between two electromagnetic/laser waves and an ion acoustic plasma wave which on average transfers energy from incoming to outgoing light waves reducing overall absorption  \cite{kruer1996energy,igumenshchev2010crossed}; and stimulated Raman scattering (SRS), which is a resonance between two electromagnetic waves, and an electron plasma wave which leads to scattered light and the generation of hot electrons \cite{rosenberg2018origins}. Also the two plasmon decay instability (TPD) will be investigated as it is the leading cause of hot electrons for current high performance implosions however there is evidence that it will be dominated by SRS in regimes of interest to IFE \cite{rosenberg2018origins}.

Mitigation of LPI can be achieved by changing the ablator material, reducing the laser intensity, reducing the laser wavelength and/or increasing the laser bandwidth. The latter of which is still theoretical \cite{bates2023suppressing,froula2025future} with initial experimental results indicating partial mitigation of CBET but less effective or perhaps inducing more SRS \cite{kanstein2025experimental,kang2025effects}. Another technology of interest to the mitigation of LPI is beam zooming, whereby the size of the beams is reduced dynamically or in stages with the imploding target \cite{igumenshchev2013laser}.

Shorter laser wavelengths offer mitigation of LPI, higher ablation pressure and higher ideal fusion gain \cite{schmitt2023importance2} but traditionally require optics that are more expensive and sensitive \cite{koechner2006solid}. Comparison of implosions across different wavelengths is challenging due to significantly different laser-plasma and hydrodynamic conditions \cite{atzeni2013energy,schmitt2023importance2}.
There are several high energy, laser facilities which use different laser wavelengths \cite{obenschain1996nike,wolford2020development,yamanaka1985inertial} but the largest implosion facilities for direct drive \cite{boehly1997omega} and indirect drive \cite{miller2004national,miquel2016laser,zheng2016laser} all use 351nm light, meaning that comparison of the impact of wavelength via experimentally diagnosed implosion performance is unfeasible.


This work goes beyond previous investigations by using hydrodynamic (adiabat, IFAR, pressure, velocity) and laser-plasma ($I \lambda^2$) scaling terms to dictate a theory for wavelength scaling implosions. 
Due to the different ablation pressures achievable by different wavelengths of light it is demonstrated that both hydrodynamic and laser-plasma stability cannot be maintained alongside implosion performance (evaluated by fusion gain).
By systematic variation of each parameter in the scaling terms it is shown that shorter wavelengths of light enable greater stability and higher performance implosions.


In Section \ref{sec:method} we will derive a new method to create comparable implosions at different wavelengths using a laser-plasma scaling term built on previous theoretical and experimental work. In Section \ref{sec:application} the method will be applied to scale an implosion from 351nm to 527nm. Section \ref{sec:alternatives} presents a systematic set of hydrodynamic scaling strategies from 351nm to 527nm that vary each scaling parameter to mitigate the reduced implosion performance caused by lower ablation pressures. Section \ref{sec:testable} will highlight a testable hypothesis about hydrodynamic stability for implosions. And the final sections include discussion and conclusions drawn from the results. Presented throughout this work are simulations using radiation-hydrodynamics code MULTI \cite{ramis2016multi} and the ray-tracing code IFRIIT \cite{colaitis2019adaptive,colaitis2021inverse} which includes a CBET model. A thermal conduction flux-limiter of 0.1 times the free streaming limit is used throughout this work although at these large scale it has little impact.


\subsection{Methodology} \label{sec:method}

Using the principles of hydrodynamic equivalence \cite{kemp2001stagnation,nora2014theory}, to scale an implosion we must maintain adiabat, implosion velocity, in-flight aspect ratio and pressure spatio-temporally within the imploding capsule. There are many phenomena in an implosion that do not abide to hydrodynamic scaling, notably fusion reactions, but also thermal conduction, radiation transport and laser-plasma interactions, to name a few. Despite this, near hydrodynamic equivalence has been demonstrated experimentally \cite{palaniyappan2020hydro} for targets of different sizes using a single wavelength of light. Since hydrodynamics is a key aspect of an implosion we will use these equivalence principles as the baseline for implosion comparison and add scaling terms for laser-plasma interactions since this will be strongest affected by the change in wavelength.

Direct drive ICF implosions are intensity limited due to LPI \cite{froula2025future,schmitt2023importance}. We will assume that implosion designs benefit from going to highest intensity that efficiently couples to the target. This is an initial assumption, and we will assume it is true regardless of wavelength. Using different laser wavelengths leads to different laser-plasma coupling mechanisms dominating absorption. Therefore to best demonstrate the advantages/disadvantages of each wavelength we must use different intensities and different peak ablation pressures, breaking hydro-equivalence. Hydro-equivalent implosions at different wavelengths are only possible far from intensities where LPI impacts absorption, with lower ablation pressures and hence not of interest to inertial fusion. With that noted, we will define an LPI scaling parameter and construct a methodology that comes as close as possible to maintaining both LPI and hydrodynamic scaling.


Here we state the ansatz that for a laser driven plasma in the nanosecond regime there is a simple relation which dictates the transition from inverse bremsstrahlung absorption to LPI dominated interactions. Based on fits to experimental data \cite{key1983study,garban1985experimental,slater1981absorption}, we select the relation \cite{atzeni2013energy,craxton2015direct}:
\begin{gather} \label{eqn:intensity_threshold}
\frac{I}{1 \mathrm{e}15 \mathrm{W/cm^{2}}} \left(\frac{\lambda}{351 \mathrm{nm}}\right)^{2} < 1,
\end{gather}
where $I$ is intensity and $\lambda$ is the laser wavelength. The aim of the scaling metric is not to say there is a sudden transition or cut-off but it is used to mark a gradual change in dominance between inverse bremsstrahlung and LPI. Since we care about relative difference the multiplicative factors can be chosen arbitrarily and only the parameters and their powers are important.

From theory we can now determine the limit of ablation pressure  depending on wavelength. First we estimate ablation pressure \cite{barlow2024optimization} ($P_{a}$) using,
\begin{subequations} \label{eqn:ablation_pressure_estimate}
\begin{gather} 
P_a=108 \mathrm{Mbar}\left(\frac{n_*}{n_{351}}\right)^{1 / 9}\left(\frac{I_{t o t}}{1 \mathrm{e}15 \mathrm{W/cm^{2}}}\right)^{7 / 9} \\
I_{t o t}=\sum_r I_r=\sum_r \frac{p_{r}}{A_r}, \\
n_*=\frac{1}{p_{tot}} \sum_r p_{r} \frac{n_r}{Z_r}
\end{gather}
\end{subequations}
where the first line comes from laser-plasma theory \cite{mora1982theoretical} and $n_{351}$ is the critical density for 351nm light. $I_{t o t}$ and $n_*$ are defined here to be calculated from numerical evaluation of the radial sum of intensity $I_r$ which is power deposited $p_{r}$ divided by area perpendicular to the radius $A_r$ (which for a 1D code can be defined, $A_r=4 \pi r_{cc}$, from the cell-centered radius $r_{cc}$) and a power deposited ($p_{tot}$) weighted sum of electron number density $n_r$ divided by charge state $Z_r$. The charge state term also comes from theory \cite{mora1982theoretical}.

Equations \ref{eqn:intensity_threshold} and \ref{eqn:ablation_pressure_estimate} can be combined with the definition of critical density, $n_c = 2 \pi c \epsilon_0 m_e / (e^2 \lambda^2)$, to determine the limit of ablation pressure relative to laser wavelength,
\begin{gather} \label{eqn:pressure_wavelength_limit}
P_a \propto \lambda^{-2/9} I^{7/9} \propto \lambda^{-16/9}.
\end{gather}
We have assumed the maximum intensity that efficiently couples to the plasma is desired, and we have seen that longer wavelengths are limited to lower ablation pressures. This has disrupted hydrodynamic equivalence which depends on scaling ablation pressure spatio-temporally. To mitigate this we will offset another hydrodynamic parameter. We have 3 hydrodynamic (IFAR, adiabat and implosion velocity) and 1 LPI parameter ($I \lambda ^2$) to choose from, in this section we will focus on mitigation via IFAR as it is the most novel and complex methodology but Section \ref{sec:alternatives} shows a systematic investigation of the other parameters.

Considering the simplified implosion dynamics of two thin plates at distance 2R accelerated toward one another by a force $F = P S$ applied as a pressure $P$ on a surface $S$,
\begin{subequations}
\begin{gather}
a \approx \frac{\Delta v}{\Delta t} \propto \frac{\Delta v^2}{R}\\
m = \rho S \Delta r \\
F =PS=ma
\end{gather}
\end{subequations}
where $m$ is mass, $\Delta r$ is thickness, and $\Delta v$ is change in velocity and peak velocity as the plates start from rest. Rearranging for pressure and holding peak velocity and density (i.e. kinetic energy density) constant, we get,
\begin{subequations}
\begin{align}
P =\frac{\rho S \Delta r}{S}a \propto \rho \Delta v^2 \frac{\Delta r}{R} \propto \frac{\Delta r}{R}.
\end{align}
\end{subequations}
For a constant density and implosion velocity the only parameter to offset the lower ablation pressure is target aspect ratio which can be combined with Equation \ref{eqn:pressure_wavelength_limit} to get,
\begin{gather} \label{eqn:lpi_scaling}
A_0 =\frac{R}{\Delta r} \propto \lambda^{16/9},
\end{gather}
where $A_0$ is the target's initial aspect ratio. This makes intuitive sense as with a weaker pressure, a thinner target is required to accelerate to the same velocity over a given distance.

\begin{figure}
\begin{subfigure}{0.4\textwidth}
  \topinset{(a)}{\includegraphics[width=1.0\linewidth,trim=0mm 0mm 0mm 0mm,clip]{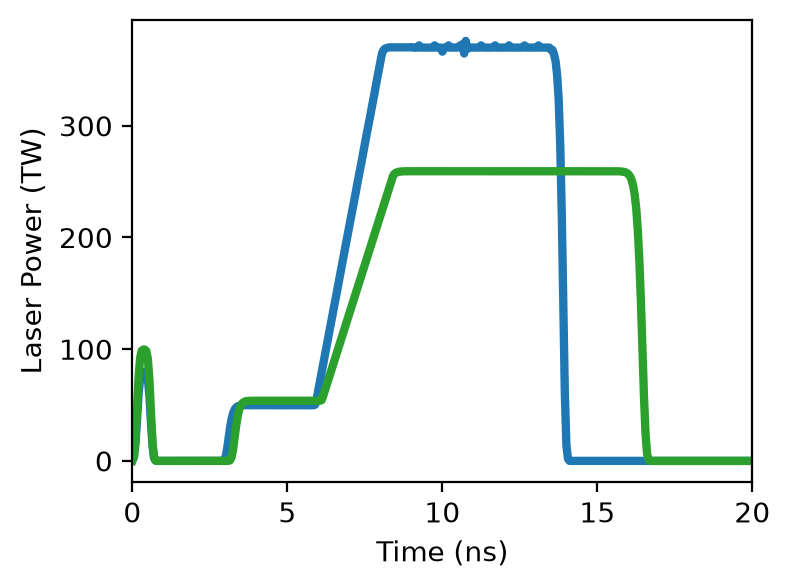}}{-0pt}{-0pt}
\end{subfigure}
\begin{subfigure}{0.3\textwidth}
  \topinset{(b)}{\includegraphics[width=1.0\linewidth,trim=0mm 0mm 0mm 0mm,clip]{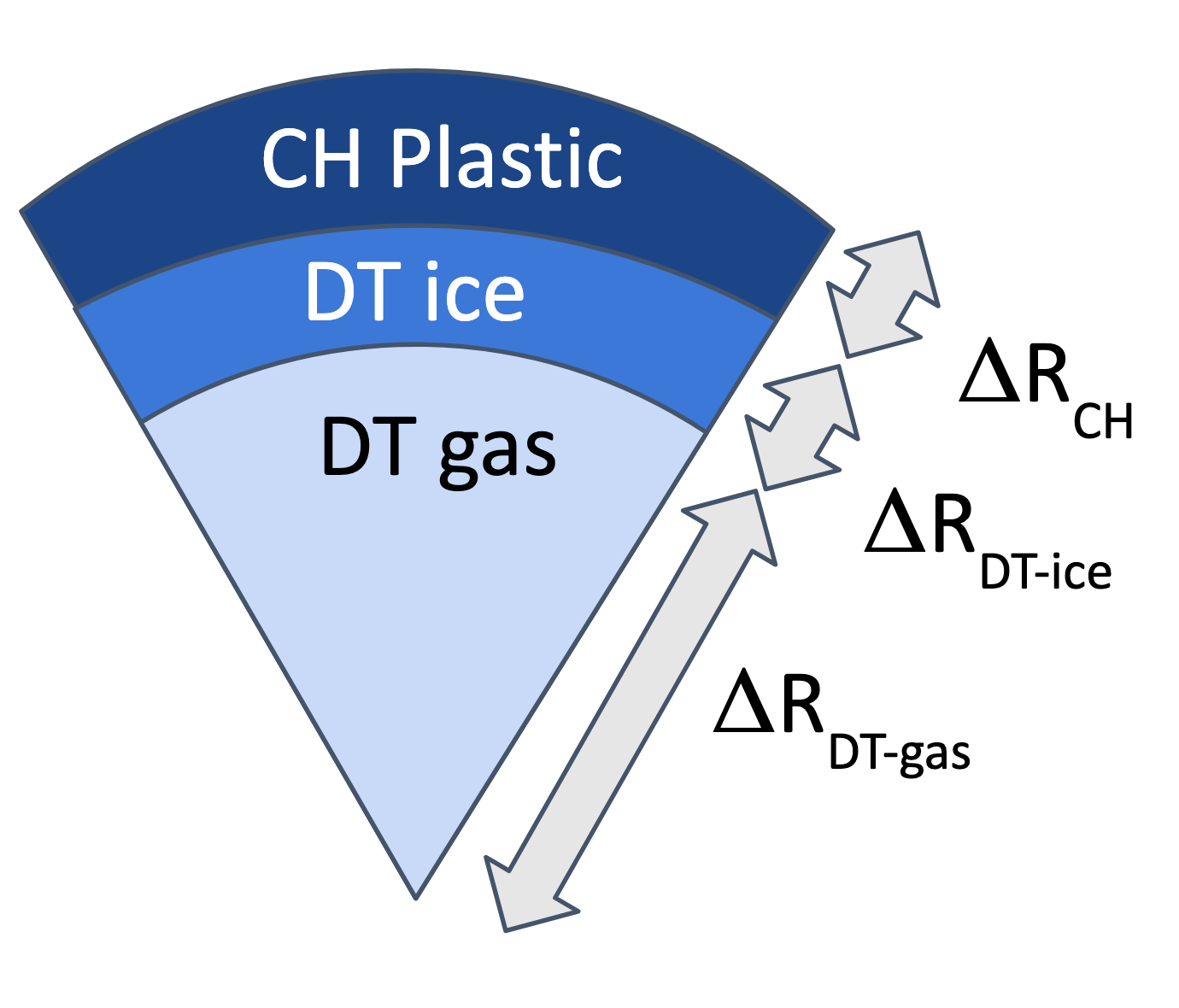}}{-0pt}{-0pt}
\end{subfigure}
\caption{(a) Laser pulse shapes and (b) target cross section (see Table \ref{tab:fixed_lpi} for values) for original implosion at 351nm (blue line) and implosion scaled using the "change aspect" method to 527nm (green line).}
\label{fig:pulse_and_target}
\end{figure}

\begin{table*}[]
\begin{tabular}{|c|c|c|c|c|c|c|c|c|c|c}
Identifier & $\lambda$ & $\Delta R_{DT-gas}$ & $\Delta R_{DT-ice}$ & $\Delta R_{CH}$ & $A_0$ & $A_0 / {\lambda_{351}}^{16/9}$ & $I_i$ & $I_{i-15} {\lambda_{351}} ^2$  \\
& ($\mathrm{n m}$) & ($\mathrm{\mu m}$) & ($\mathrm{\mu m}$) & ($\mathrm{\mu m}$) &  & & ($\mathrm{W/cm^2}$) &   \\
\hline
original & 351 & 1940 & 248 & 52.0 & 7.47 & \cellcolor{purple!15} 7.47 & 5.96e14 & \cellcolor{purple!15} 0.596 \\
same pulse & 527 & 1940 & 248 & 52.0 & 7.47 & \cellcolor{yellow!15} 3.63 & 5.96e14 & \cellcolor{yellow!15} 1.34 \\
change aspect & 527 & 2603 & 148 & 33.0 & 15.4 & 7.48 & 2.66e14 & 0.600
\end{tabular}
\caption{\label{tab:fixed_lpi} Key parameters used to scale implosions for laser-plasma and hydrodynamic instabilities. Implosion identifier, target specifications ($\Delta R_{DT-gas}$), ($\Delta R_{DT-ice}$) and ($\Delta R_{CH}$), target initial aspect ratio ($A_0$), target aspect scaling factor with laser wavelength normalized to 351nm ($A_0 / {\lambda_{351}}^{16/9}$), peak laser power per unit initial surface area ($I_i$) and the laser plasma scaling ($I_{i-15} {\lambda_{351}} ^2$) which has been normalised to 1e15 $\mathrm{W/cm^2}$ and 351nm. The yellow highlights indicate scaling values which deviate more >10\% from the original which is highlighted red.}
\end{table*}

\begin{figure}
\begin{subfigure}{0.4\textwidth}
  \includegraphics[width=1.0\linewidth,trim=0mm 0mm 0mm 0mm,clip]{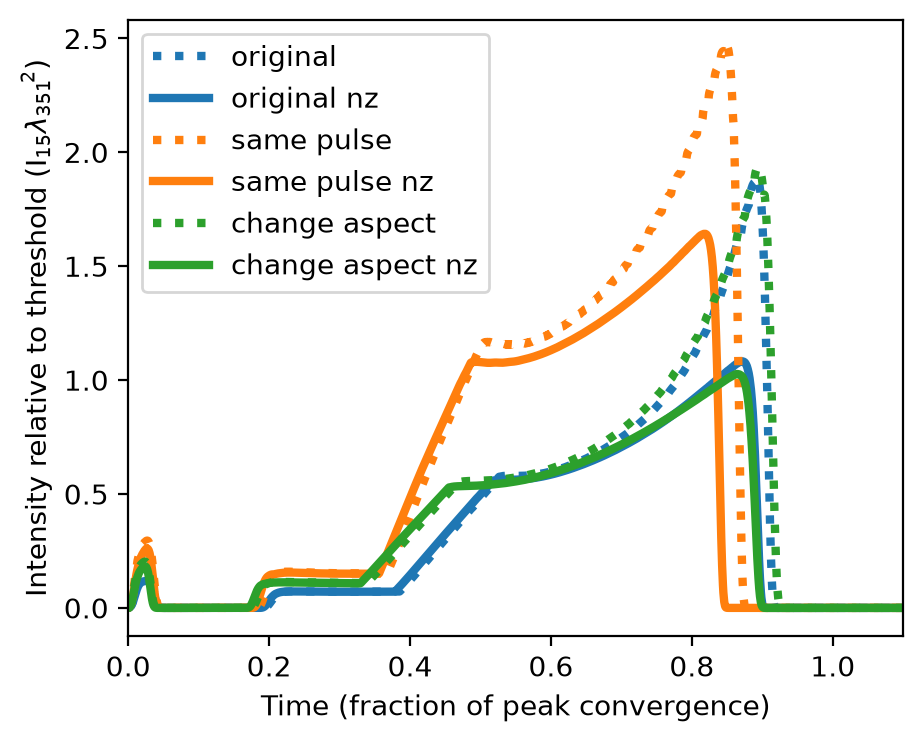}
\end{subfigure}
\caption{\label{fig:intensity_normalised} Comparison of LPI scaling metric in Equation \ref{eqn:intensity_threshold} plot against time (normalized by the time of peak convergence) for the "original" implosion designed at 351nm with normal incident rays equivalent to perfect zooming (blue dotted line) and a fixed beam shape (blue solid line); the same target and similar pulse at 527nm using normal incidence (orange dotted line) and fixed beam size (orange solid lines); and an implosion at 527nm scaled according to Equation \ref{eqn:lpi_scaling} with normal incidence (green dotted line) fixed beam size (green solid lines). The fixed beam size is SG = 3.6, $R_b/R_t = 0.64$ and is denoted by "nz" for "no zooming".}
\end{figure}

\begin{figure*}
\begin{subfigure}{0.4\textwidth}
  \topinset{(a)}{\includegraphics[width=1.0\linewidth,trim=0mm 0mm 0mm 0mm,clip]{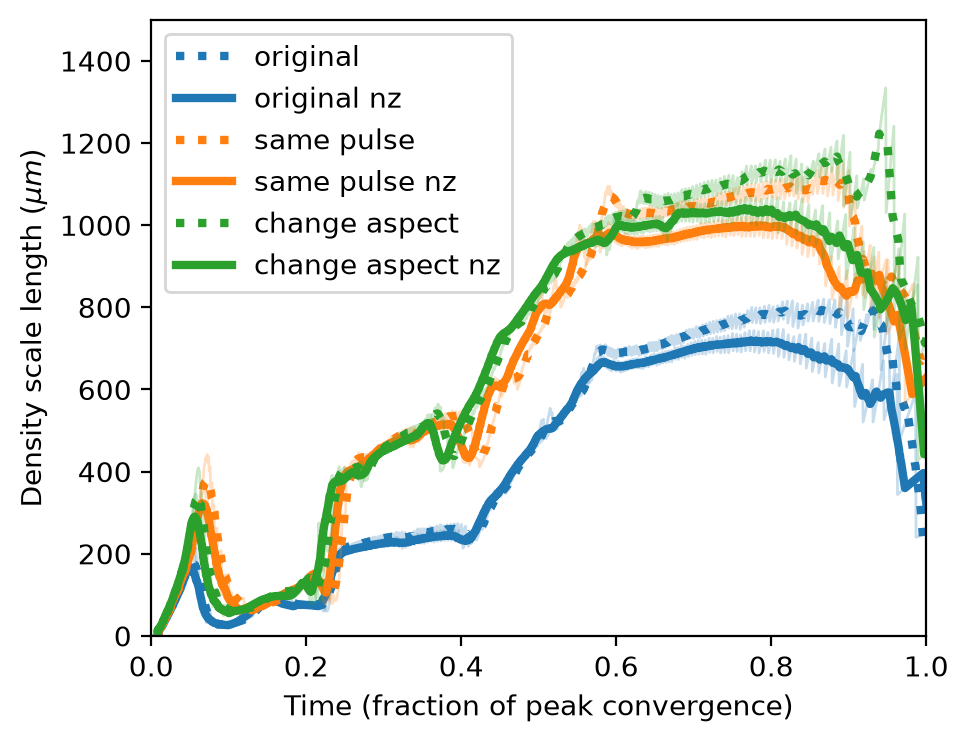}}{-0pt}{-0pt}
\end{subfigure}
\begin{subfigure}{0.4\textwidth}
  \topinset{(b)}{\includegraphics[width=1.0\linewidth,trim=0mm 0mm 0mm 0mm,clip]{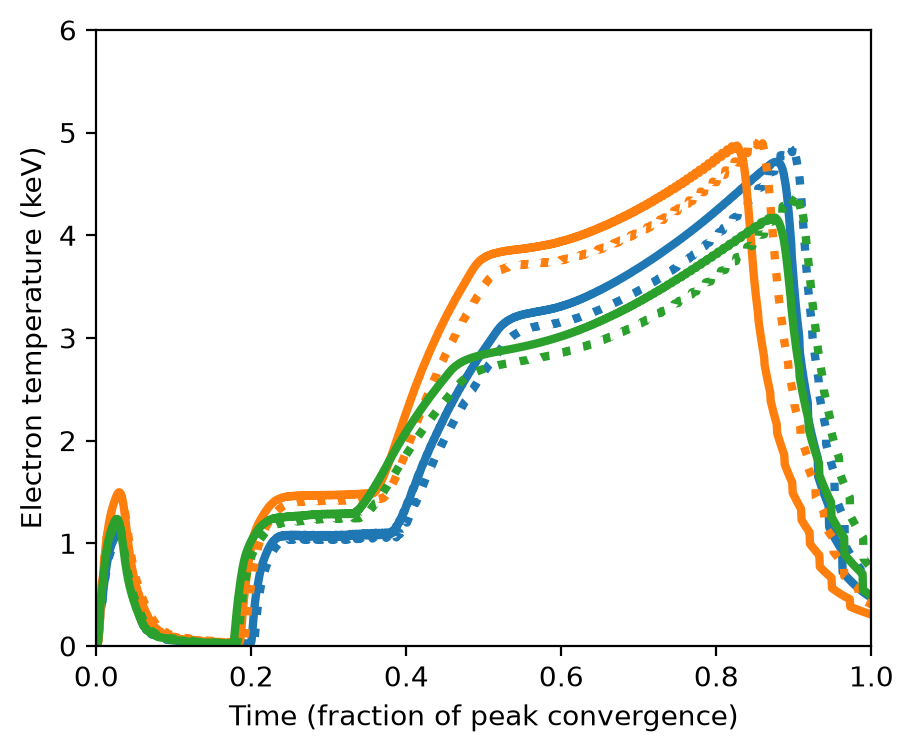}}{-0pt}{-0pt}
\end{subfigure}
\begin{subfigure}{0.4\textwidth}
  \topinset{(c)}{\includegraphics[width=1.0\linewidth,trim=0mm 0mm 0mm 0mm,clip]{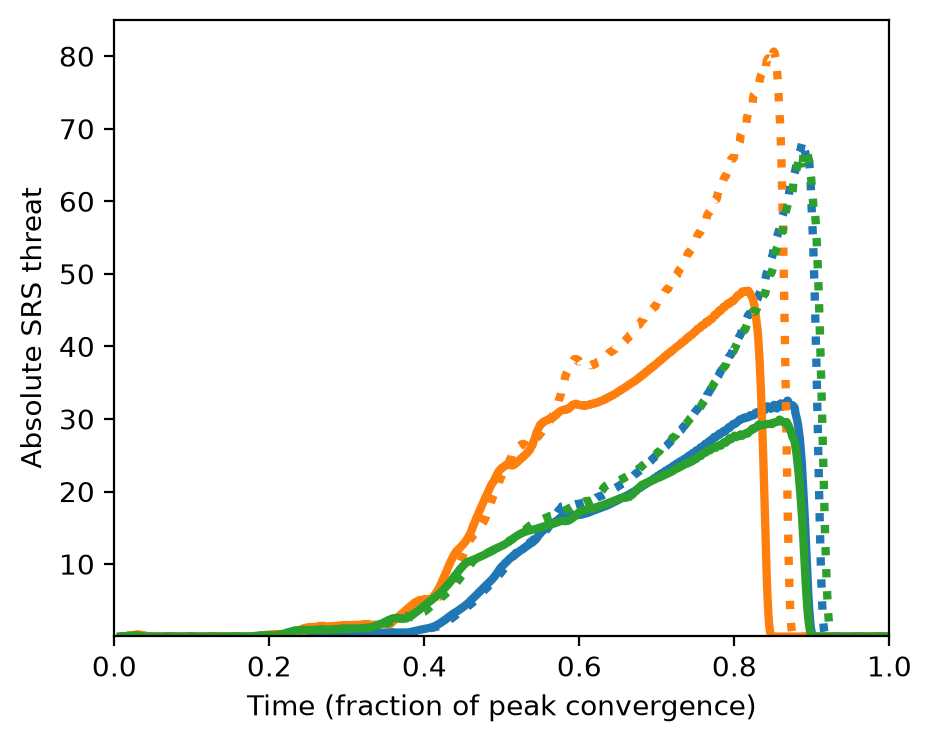}}{-0pt}{-0pt}
\end{subfigure}
\begin{subfigure}{0.4\textwidth}
  \topinset{(d)}{\includegraphics[width=1.0\linewidth,trim=0mm 0mm 0mm 0mm,clip]{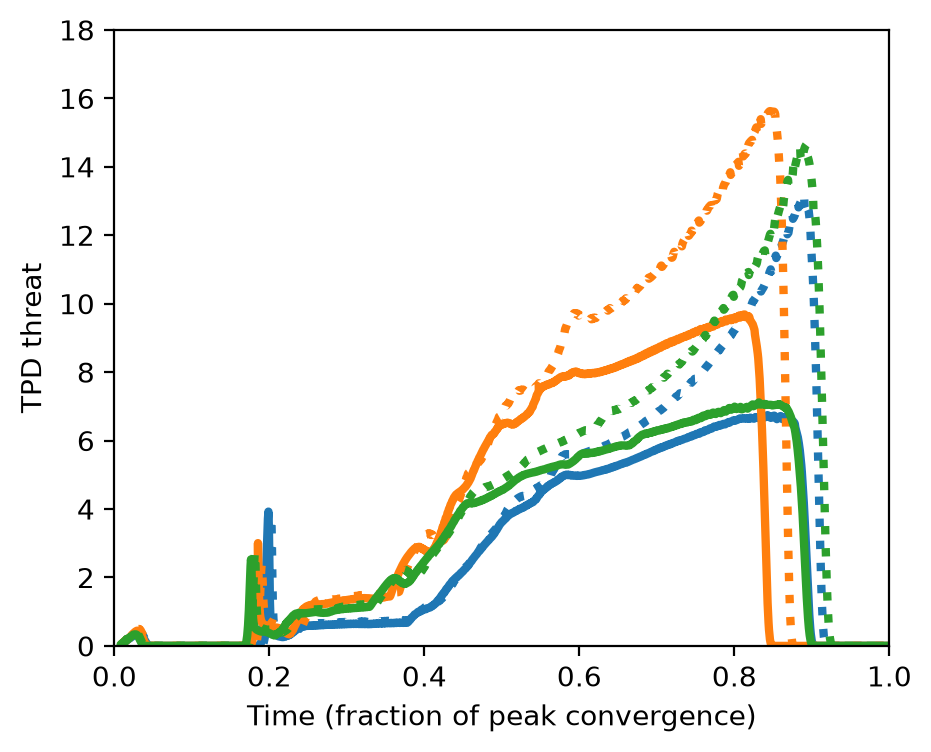}}{-0pt}{-0pt}
\end{subfigure}

\caption{Parameters relevant to laser-plasma scaling all of which are evaluated at the quarter critical surface, see Equations \ref{eqn:srs_threat} and \ref{eqn:tpd_threat}. Lines and colours share the same significance as in Figure \ref{fig:intensity_normalised}. Density scale length has been time averaged over 0.3 ns to reduce noise and make the data easier to interpret. The unaveraged data is shown as a partially transparent overlay.}
\label{fig:lpi_scaling}
\end{figure*}

\begin{figure}
\begin{subfigure}{0.45\textwidth}
  \includegraphics[width=1.0\linewidth,trim=0mm 0mm 0mm 0mm,clip]{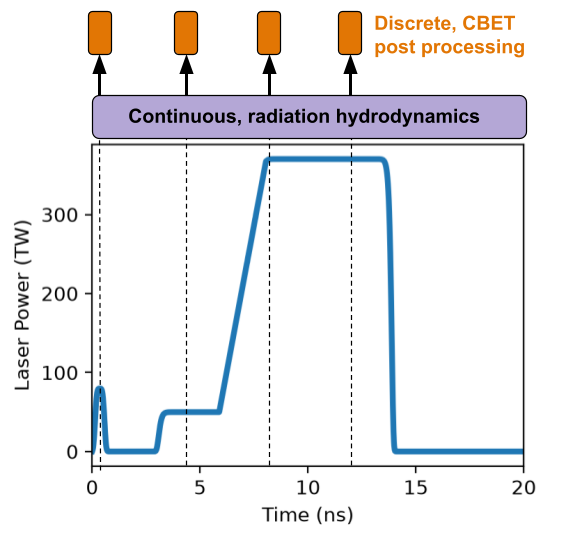}
\end{subfigure}
\caption{\label{fig:polaris_schematic} Schematic to display the interaction between the two codes used to evaluate the implosion and illumination. The 1D radiation hydrodynamics code MULTI has an internal 3D ray-tracing model that is used to simulate an isotropic implosion (including the ability to estimate reduced absorption due to finite beam size). A more detailed model of laser-plasma interactions (IFRIIT) is given a 3D projection of the MULTI simulation's isotropic plasma conditions at key times to evaluate laser absorption and illumination uniformity including the impact of CBET and laser bandwidth ("post-processing").}
\end{figure}

\begin{figure*}
\begin{subfigure}{0.33\textwidth}
  \topinset{(a) \hspace{2cm} original}{\includegraphics[width=1.0\linewidth,trim=0mm 0mm 0mm 0mm,clip]{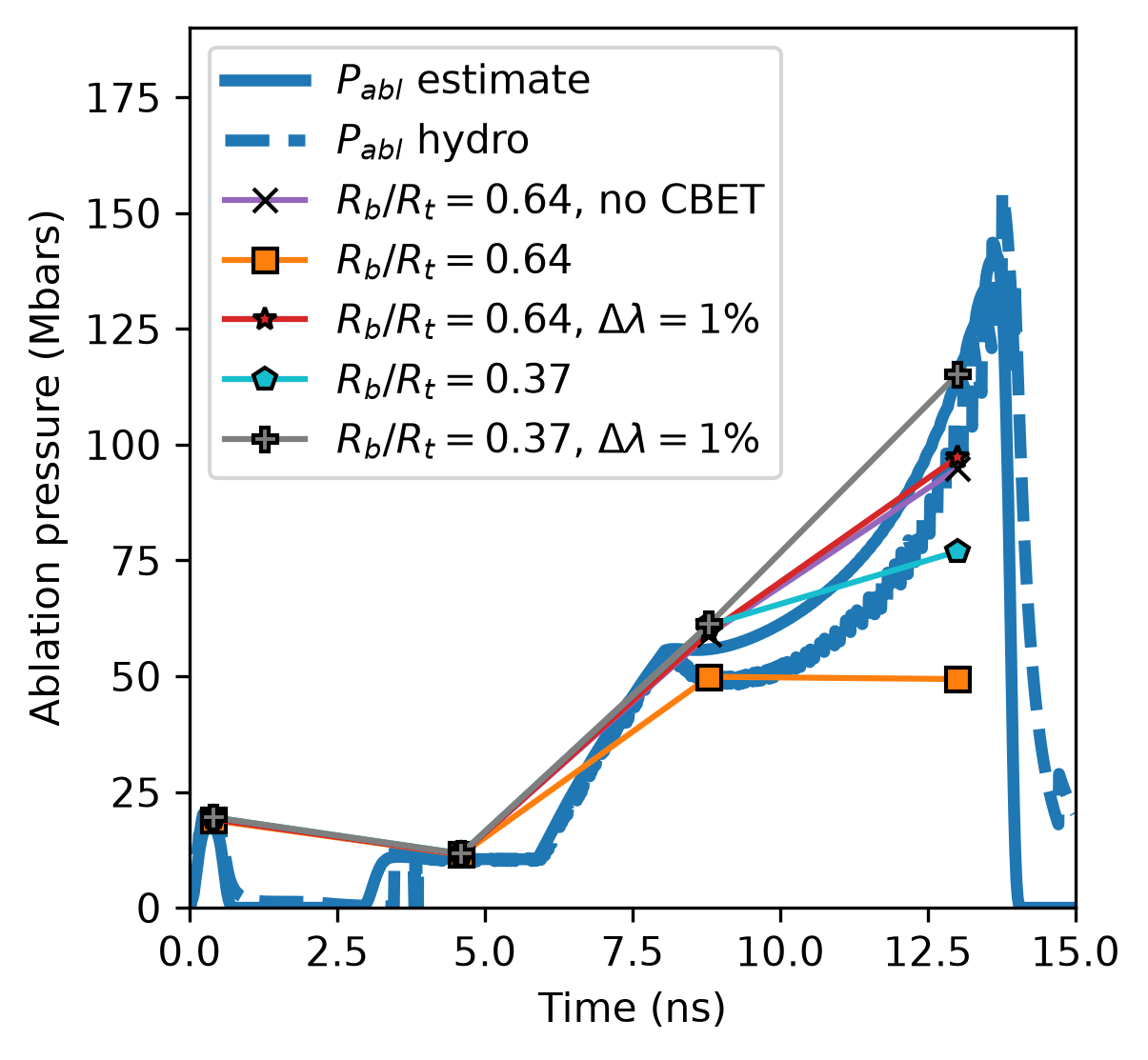}}{-10pt}{-0pt}
\end{subfigure}
\begin{subfigure}{0.33\textwidth}
  \topinset{(b) \hspace{2cm} same pulse}{\includegraphics[width=1.0\linewidth,trim=0mm 0mm 0mm 0mm,clip]{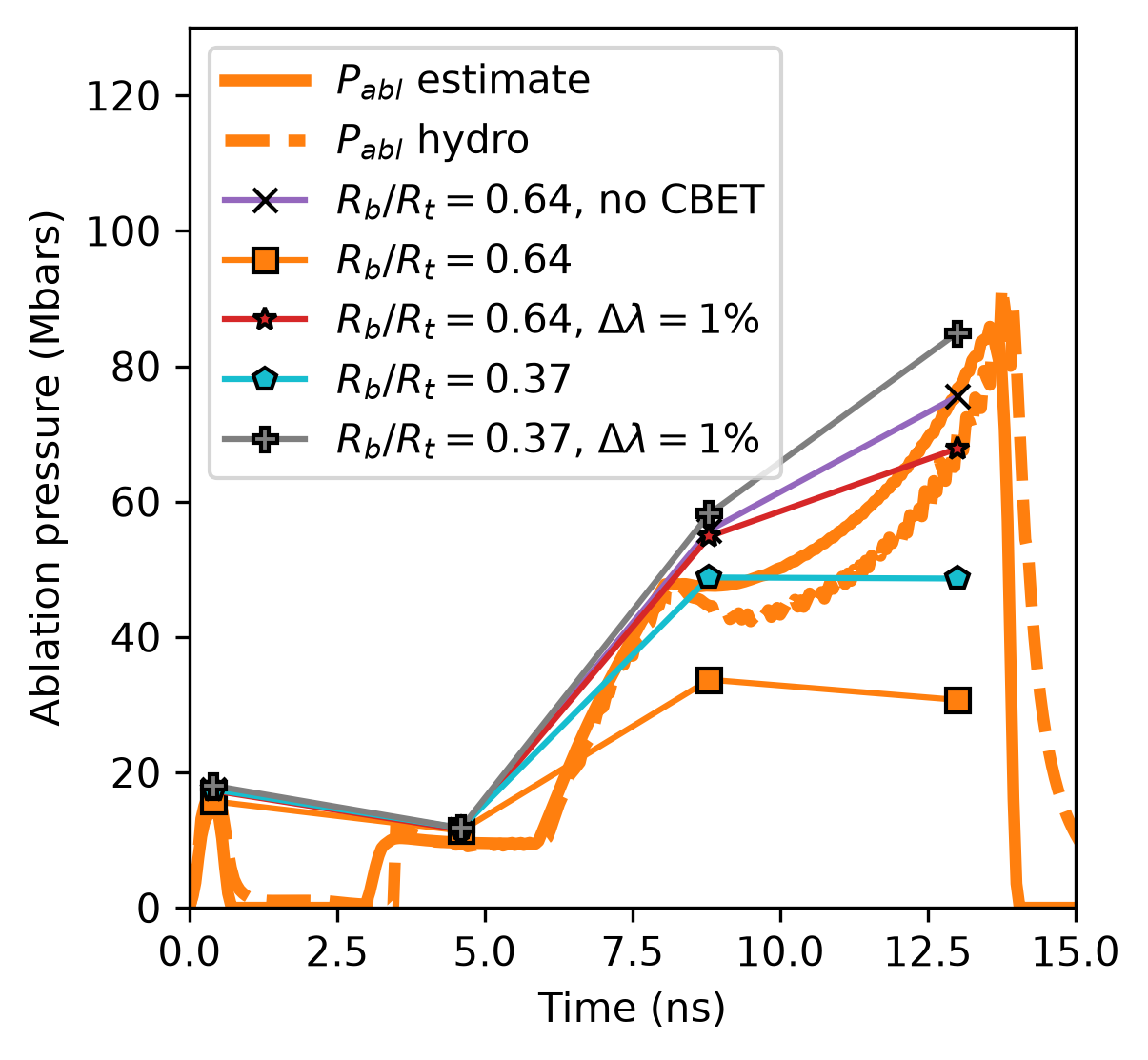}}{-10pt}{-0pt}
\end{subfigure}
\begin{subfigure}{0.315\textwidth}
  \topinset{(c)  \hspace{2cm} change aspect}{\includegraphics[width=1.0\linewidth,trim=0mm 0mm 0mm 0mm,clip]{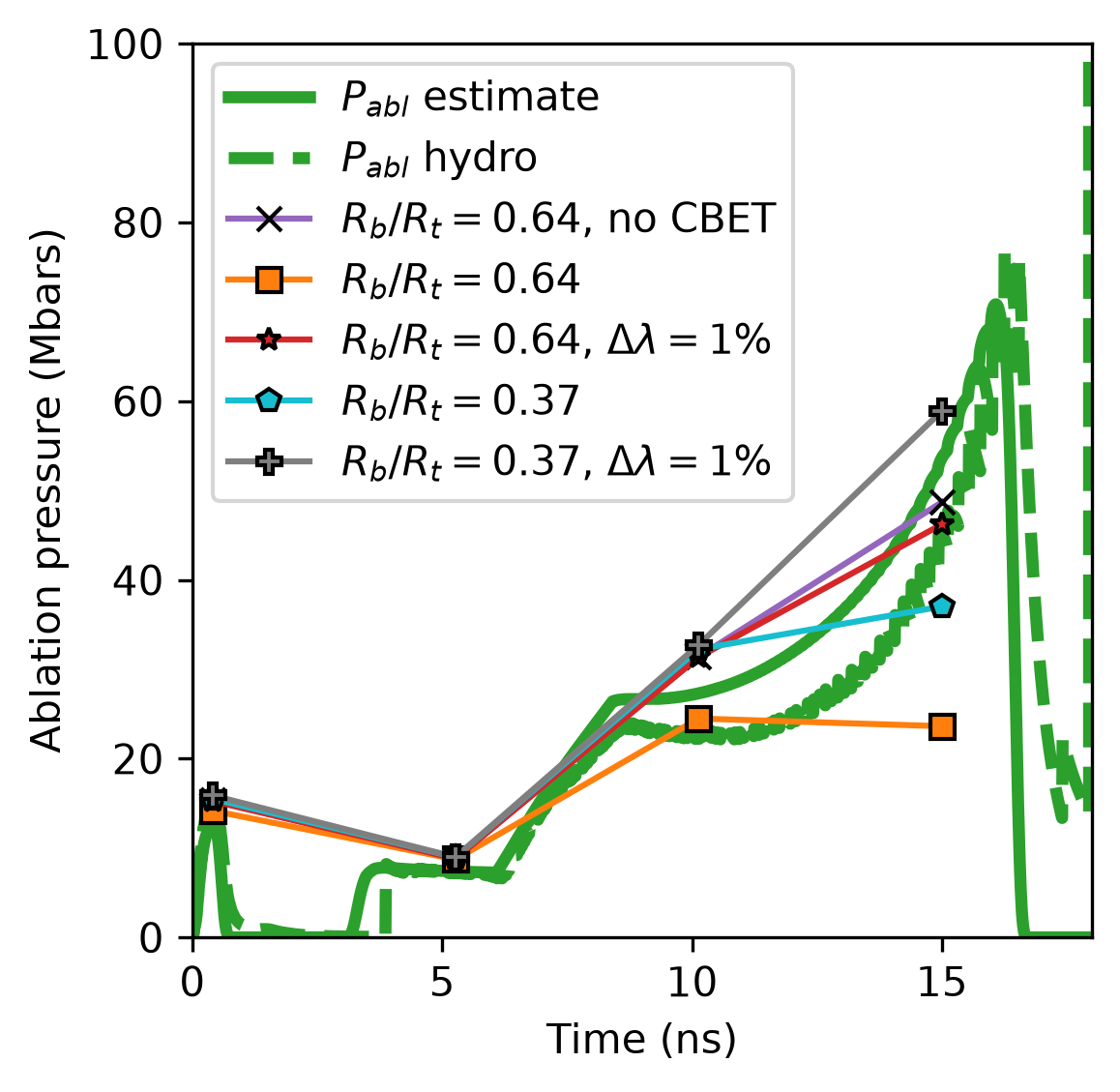}}{-10pt}{-0pt}
\end{subfigure}
\begin{subfigure}{0.33\textwidth}
  \topinset{(d)}{\includegraphics[width=1.0\linewidth,trim=0mm 0mm 0mm 0mm,clip]{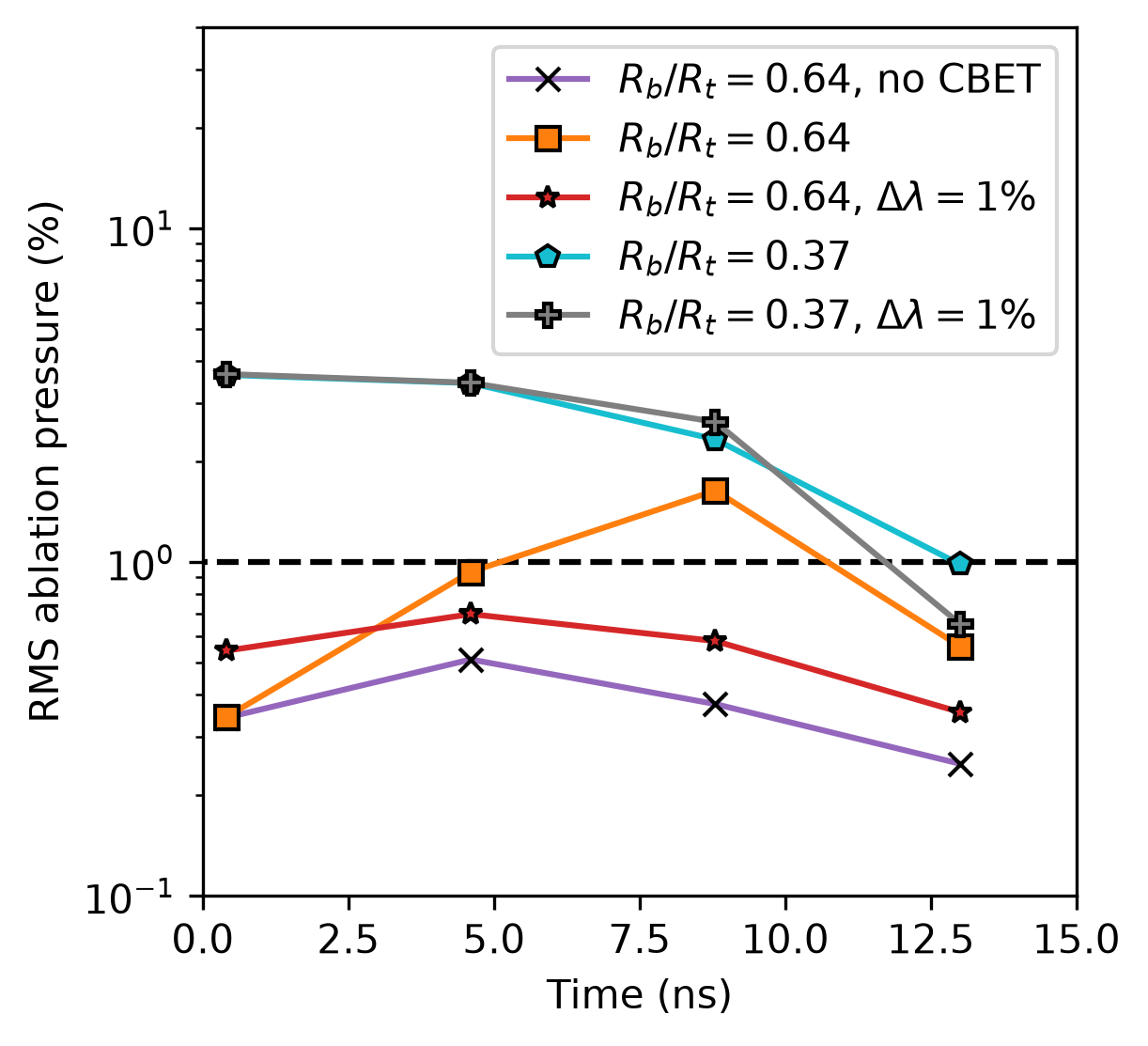}}{-0pt}{-0pt}
\end{subfigure}
\begin{subfigure}{0.33\textwidth}
  \topinset{(e)}{\includegraphics[width=1.0\linewidth,trim=0mm 0mm 0mm 0mm,clip]{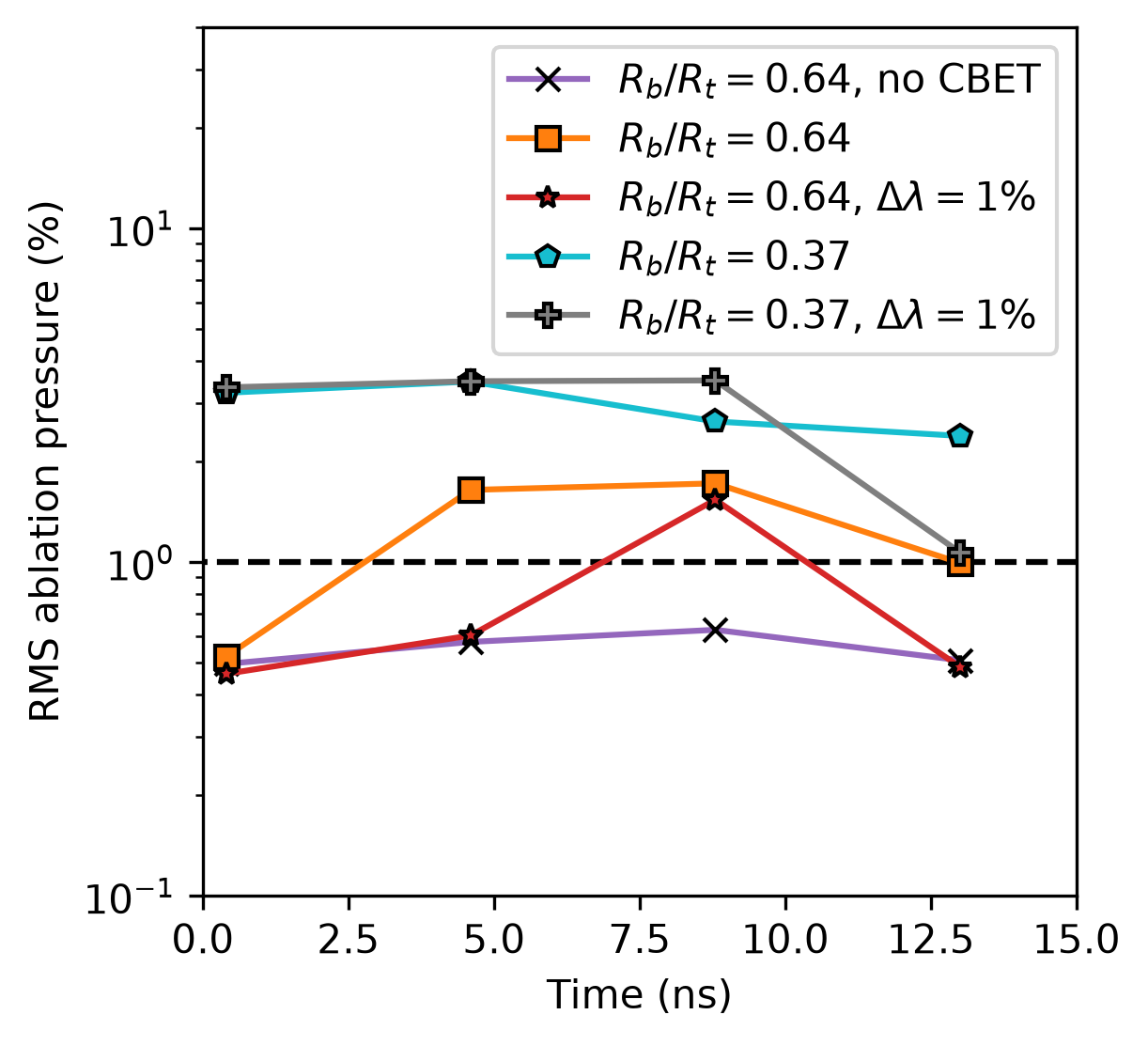}}{-0pt}{-0pt}
\end{subfigure}
\begin{subfigure}{0.33\textwidth}
  \topinset{(f)}{\includegraphics[width=1.0\linewidth,trim=0mm 0mm 0mm 0mm,clip]{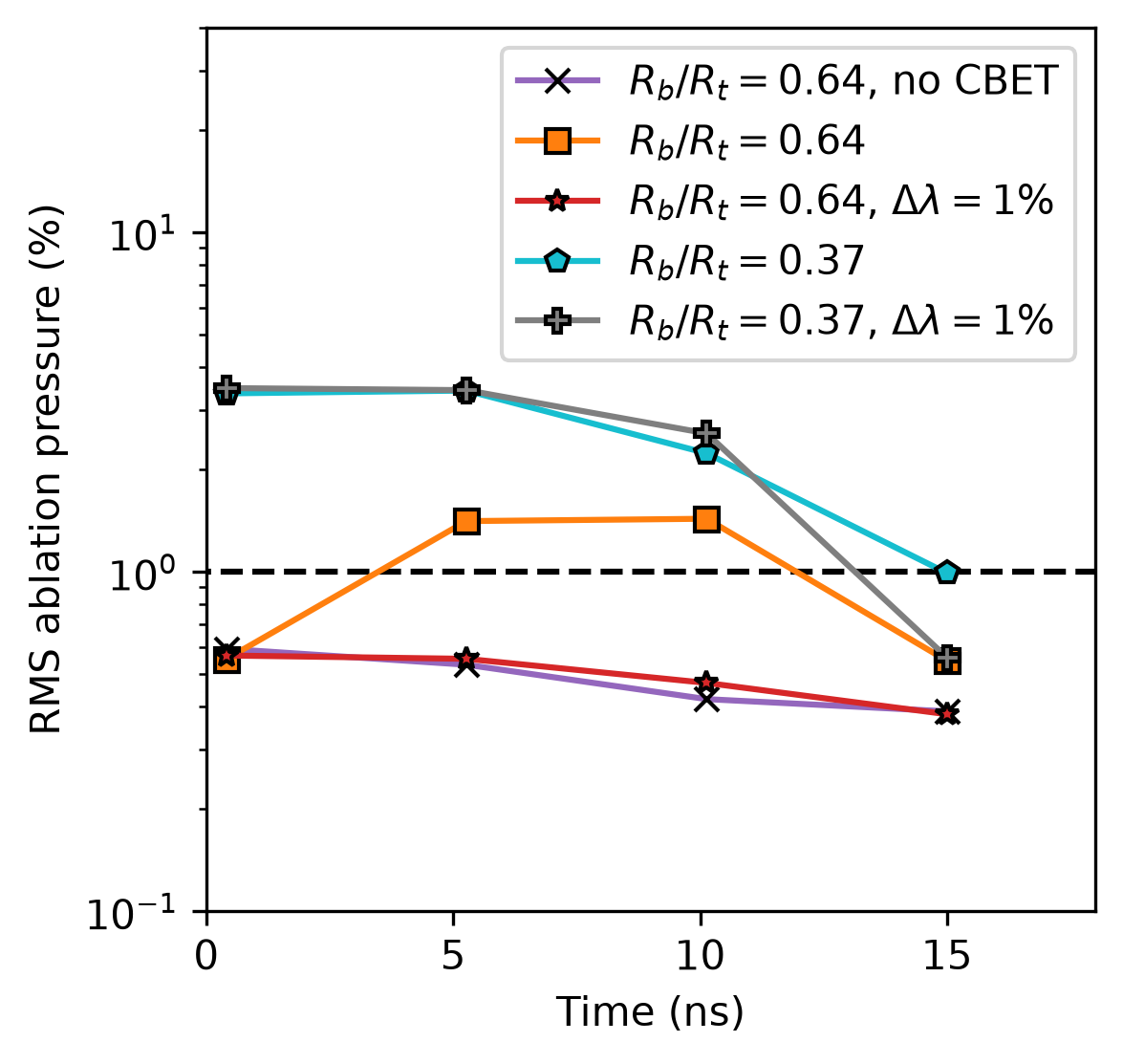}}{-0pt}{-0pt}
\end{subfigure}
\caption{\label{fig:ablation_pressure_cbet} (a,b,c) Ablation pressure against time, where the solid lines are evaluated using Equation \ref{eqn:ablation_pressure_estimate} for normal incident rays and the dashed lines indicate the pressure evaluated at the ablation front. The data-point markers indicate post-processing evaluations at discrete times with 3D ray-tracing and Equation \ref{eqn:ablation_pressure_estimate} using illumination configurations indicated in the legend. (d,e,f) shows the uniformity of the ablation pressure evaluated as an RMS. (a,d) the original implosion at 351nm, (b,e) the same target and similar pulse to the original but at 527nm and (c,f) implosion at 527nm scaled according to Equation \ref{eqn:lpi_scaling}.}
\end{figure*}

\begin{table}[]
\begin{tabular}{|c|c|c|c|c|c|c|c|c|c}
Identifier & \multicolumn{2}{c|}{no CBET}  &  \multicolumn{2}{c|}{CBET} &  \multicolumn{2}{c|}{CBET, $\Delta \lambda = 1\%$} \\
 & (\%) & (Mbar) & (\%) & (Mbar) &  (\%) & (Mbar) \\
\hline
original & 99.8 & 59.1 & \cellcolor{purple!15} 91.3 & 49.9 & \cellcolor{purple!15} 99.6 & 59.5 \\
same pulse & 98.5 & 55.8 & \cellcolor{yellow!15} 69.3 & 33.7 & 97.0 & 54.9 \\
change aspect & 99.6 & 31.4 & 86.7 & 24.5 & 99.6 & 31.4 \\
\end{tabular}
\caption{\label{tab:absorptin_fractions} Percentage of laser energy absorbed to laser energy incident and ablation pressure for beam $R_b/R_t = 0.64$ at the third post-processing time shown in Figure \ref{fig:ablation_pressure_cbet}. Red highlights show the absorption for the original implosion and yellow highlights show deviation of >5\% from the original.}
\end{table}

\begin{figure*}
\begin{subfigure}{0.4\textwidth}
  \topinset{(a)}{\includegraphics[width=1.0\linewidth,trim=0mm 0mm 0mm 0mm,clip]{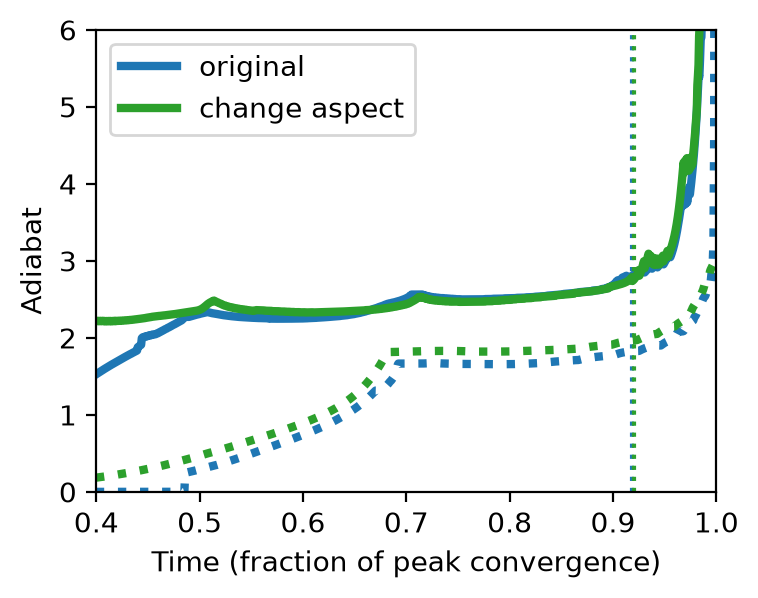}}{-0pt}{-0pt}
\end{subfigure}
\begin{subfigure}{0.4\textwidth}
  \topinset{(b)}{\includegraphics[width=1.0\linewidth,trim=0mm 0mm 0mm 0mm,clip]{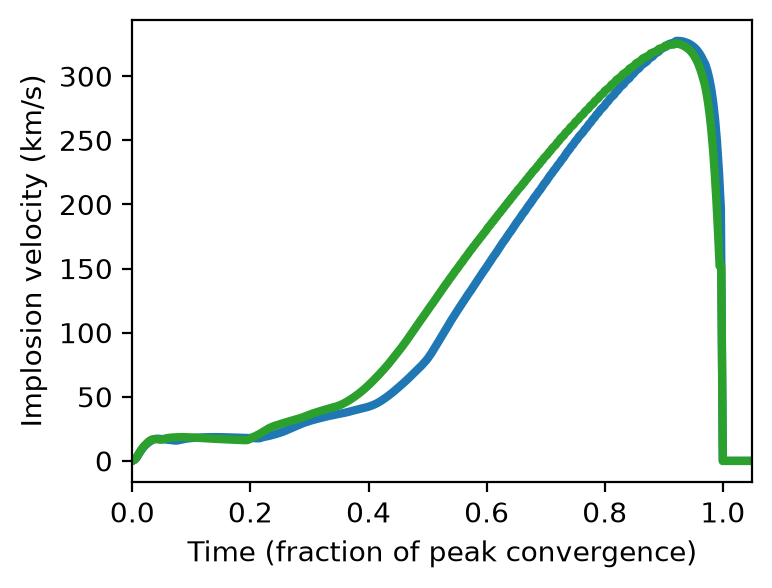}}{-0pt}{-0pt}
\end{subfigure}
\begin{subfigure}{0.4\textwidth}
  \topinset{(c)}{\includegraphics[width=1.0\linewidth,trim=0mm 0mm 0mm 0mm,clip]{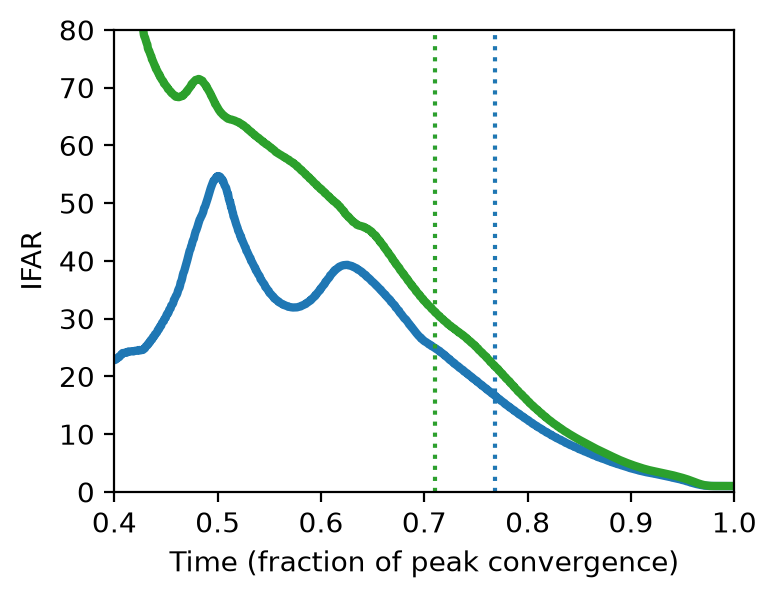}}{-0pt}{-0pt}
\end{subfigure}
\begin{subfigure}{0.4\textwidth}
  \topinset{(d)}{\includegraphics[width=1.0\linewidth,trim=0mm 0mm 0mm 0mm,clip]{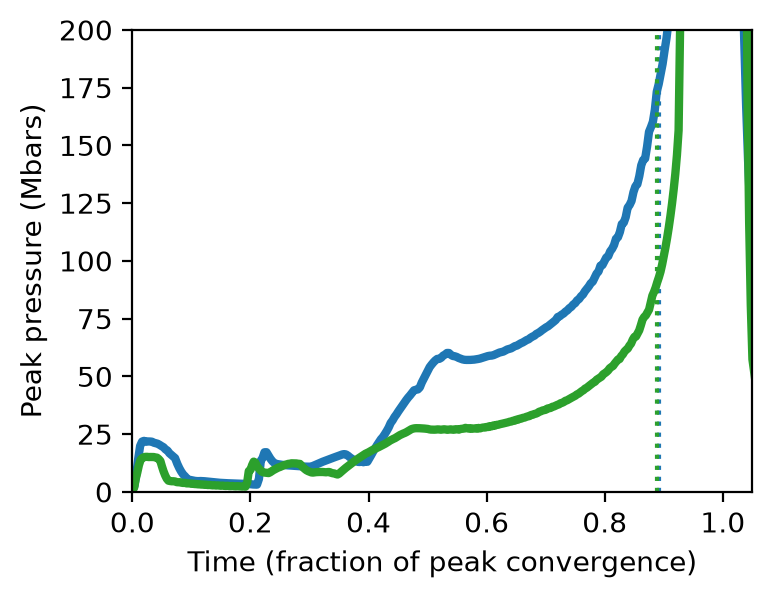}}{-0pt}{-0pt}
\end{subfigure}
\caption{Hydrodynamic equivalence parameters plot against time normalized to peak convergence for the "original" implosion designed at 351 nm (blue lines) and the "change aspect" implosion which was scaled to 527 nm (green lines). (a) solid line is mass averaged adiabat, the dotted line is the minimum adiabat and the dotted vertical lines indicate the time of peak velocity. (b) implosion velocity. (c) inflight aspect ratio and the dotted vertical line indicates the time when the ablation front crosses 2/3 of the initial gas region radius. (d) peak pressure and the dotted vertical line indicates the maximum ablation pressure according to Equation \ref{eqn:ablation_pressure_estimate}.}
\label{fig:hydro_scaling}
\end{figure*}

\begin{table*}
\input{compare_implosions_table.tex}
\caption{\label{tab:wavelength_scalings} Simulation results for different wavelength and pulse-shaping strategies. Red highlights indicate scaling terms to be matched and yellow highlights indicate 20\% deviations (except $v_{imp}$ and CR which is 10\%) from the 351nm original (or the no zooming equivalent, denoted by "nz"). Identifier, laser wavelength ($\lambda$), laser energy incident ($E_L$), fusion energy released per unit laser energy incident (Gain), minimum adiabat ($\alpha_{min}$), unablated DT mass averaged adiabat ($\alpha_{ave}$), implosion velocity ($v_{imp}$), inflight aspect ratio (IFAR), peak ablation pressure ($P_{abl}$) and intensity ($I$) calculated using Equation \ref{eqn:ablation_pressure_estimate} which was averaged over $0.5 \mathrm{ns}$, LPI scaling term including intensity as previous but normalized by 1e15 $\mathrm{W/cm^2}$ and wavelength normalized by 351nm ($I_{15} \lambda_{351}^{\,2}$), convergence ratio (CR), neutron averaged areal density ($\rho R$) and neutron averaged pressure ($P_{max}$).}
\end{table*}

\subsection{Application: Aspect ratio scaling an implosion from 351nm to 527nm} \label{sec:application}

Figure \ref{fig:pulse_and_target} shows the laser pulses and target cross section for an implosion designed at laser wavelength of 351nm and then transferred to 527nm using the "change aspect" method outlined above. Table \ref{tab:fixed_lpi} lists the target layer thicknesses. From these thicknesses and the laser power we can calculate the scaling constants to match between the two implosions  $A_0 / {\lambda_ {351}} ^{16/9} \approx 7.5$ and $I_{i-15} \lambda_{351} \! ^2 \approx 0.60$ from the original implosion. Where $\lambda_{351} = \lambda / 351 \mathrm{nm}$ and $I_{i-15}$ is the peak laser power per target initial surface area normalized to 1e15 $\mathrm{W/cm^2}$. For the 527nm target we can calculate $A_0 = (527/351)^{16/9} \times 7.47 = 15.4$. Now we must choose a radius for the 527nm target, we can define it so the two targets at different wavelengths and radii have the same mass,
\begin{subequations}
\begin{gather}  \label{eqn:mass_equivalance}
M = \frac{4 \pi}{3} \rho (R^3 - (R - \Delta R_{shell})^3) \\
\left( \frac{R_{351} A_{0-527}}{A_{0-351}} \right) ^3 \frac{A_{0-351} \! ^3 - (A_{0-351} - 1)^3}{A_{0-527} \! ^3 - (A_{0-527} - 1)^3} = R_{527} \! ^3.
\end{gather}
\end{subequations}
Using $A_{0-527} = 15.4$, $A_{0-351} = 7.47$ and $R_{351} = 2240 \mu m$, we get $R_{527} = 2784 \mu m$, $\Delta R_{DT-gas-527} = 2603 \mu m$ and $\Delta R_{shell-527} = 181 \mu m$ as shown in Table \ref{tab:fixed_lpi}. 

Once the target radius and shell thickness are determined the ratio of DT-ice to CH is selected to match the mass distribution in the original target. The picket and foot of the pulse are chosen to match the adiabat set in the original implosion and the plateau height is calculated by matching $I_{15} \lambda_{351} \! ^2 \approx 0.60$ as shown in Table \ref{tab:fixed_lpi}.

To simulate the impact isotropic radiation hydrodynamics code MULTI will be used. Despite using 1D hydrodynamics the laser illumination and ray tracing can be calculated in 3D for a single beam and a 3D projection of the target. To evaluate the laser plasma-scaling relation it is useful to consider two examples, normal incident rays and a fixed finite beamspot. Sphereically uniform normal incindence rays are not considered technically viable for inertial fusion but are the ideal limit of beam zooming. The finite beam size evaluated here is selected to be with super gaussian order SG = 3.6 and $1/e$ radius of 1428 µm giving a beam to target radius $R_b/R_t = 0.64$.

Figure \ref{fig:intensity_normalised} shows the success of this scaling in terms of maintaining $I_{15} \lambda_{351} \! ^2$ consistent with the original implosion, where $I_{15}=I_{tot}/1 \mathrm{e}15 \mathrm{W/cm^{2}}$ according to Equation \ref{eqn:ablation_pressure_estimate}b. For comparison an "unscaled" implosion using the same target and similar laser pulse but at 527nm is included and labelled as "same pulse" (the only modification was a change to the picket height to match the adiabat and shock timing of the "original" implosion). When comparing "original" and "same pulse" there are differences in $I_{15} \lambda_{351} \! ^2$ and coast-time, the gap between when the laser is switched off and when peak convergence occurs. Both the normal incidence rays and the fixed beam spot labelled as "nz" for no zooming, demonstrate the closer match in scaled intensity between the "original" and "change aspect".

\textcolor{\autocolor}{Figure \ref{fig:lpi_scaling} investigates the LPI scaling in greater depth. The quarter critical surface is selected as the point of evaluation as it is where the absolute instabilities have their largest growth rates. However this may not be the location of maximum LPI particularly in the LPI dominated regime were the laser wave is depleted before reaching the quarter critical density. From the literature an absolute SRS threshold ($I_{th-ASRS}$) and threat ($\eta_{ASRS}$) can be defined as such \cite{liu1973raman,afeyan1985stimulated}}
\begin{subequations} \label{eqn:srs_threat}
\begin{gather} 
I_{th-ASRS}\,[10^{14}\,\mathrm{W/cm^2}] \approx 990 \;\lambda_{\mu m}^{-2/3}\,L_{n,\mu m}^{-4/3}, \\ 
\eta_{ASRS}=\frac{I_{14}}{I_{th-ASRS}}
\end{gather}
\end{subequations}
\textcolor{\autocolor}{where $L_{n_e,\mu m} = \frac{n_e}{|dn_e/dr|}$, $n_e$ is the electron number density and $r$ is the radius. Similar can be done for the two plasmon-decay instability (TPD), \cite{simon1983inhomogeneous}}
\begin{subequations} \label{eqn:tpd_threat}
\begin{gather} 
I_{th-TPD}\,[10^{14}\,\mathrm{W/cm^2}] \approx 82\,\frac{T_{e}\,[\mathrm{keV}]}{\lambda\,[\mu\mathrm{m}]\;L_n\,[\mu\mathrm{m}]}, \\
\eta_{TPD}=\frac{I}{I_{th-TPD}}.
\end{gather}
\end{subequations}
\textcolor{\autocolor}{In Figure \ref{fig:lpi_scaling} c and d, the 527nm implosion with the "same pulse" shows an increase in ASRS and TPD throughout the implosion whereas the 351nm "original" and the 527nm "change aspect" seem to be much closer in LPI threat. This is in agreement with the hypothesis that Equation \ref{eqn:lpi_scaling} can be used to produce similar LPI environments for different wavelengths of light (wavelength scaling). However, this comes with the caveat that LPI are non-linear and kinetic and we are very limited in our predictive capabilities using a radiation-hydrodynamics code (dependent on the fluid and geometric optics approximations).}

\textcolor{\autocolor}{SRS is believed to be a bigger threat than TPD at IFE scales due to larger scale lengths and higher electron temperatures at quarter critical density and this is reflected in the magnitude of the threat values for each, of order 3 to 4 times higher for ASRS than for TPD. Here we focus on absolute SRS at the quarter critical surface but convective SRS occurs at a range of densities and may dominate depending on the plasma conditions.}


Figure \ref{fig:polaris_schematic} shows how a radiation hydrodynamics code and laser-plasma interaction model IFRIIT are used to further evaluate the impact of LPI on these implosions. In order to apply this method we must first define laser configurations to illuminate the target. Here we select an 80 beam icosahedron configuration. For beam spots we evaluate a configuration with SG = 3.6, $R_b/R_t = 0.64$ and another with SG = 3.6, $R_b/R_t = 0.37$ in all 80 ports. The latter of which is intended to look like a zooming configuration with smaller beamspots to track the imploding target \cite{igumenshchev2013laser}. $R_b/R_t = 0.64$ is evaluated without CBET, and both beam spots are evaluated with CBET and CBET plus 1\% laser bandwidth, as shown in Figure \ref{fig:ablation_pressure_cbet}. Table \ref{tab:absorptin_fractions} shows the absorption fractions and ablation pressure for the third post processing time in Figure \ref{fig:ablation_pressure_cbet} for beam spots $R_b/R_t = 0.64$.

Figure \ref{fig:ablation_pressure_cbet} a and c show a similar drop in ablation pressure due to CBET while b shows an even larger drop. This difference is quantified in Table \ref{tab:absorptin_fractions} which shows $> 2$ times more CBET in simulations that have not used the scaling method with energy deposition dropping 30\% for "same pulse" but only 13\% for "same aspect". Similarly we see drop in ablation pressure of 40\% for "same pulse" compared to 22\% for "same aspect". The table is evaluated at the third post-processing time shown in Figure \ref{fig:ablation_pressure_cbet}. At this time laser-coupling to the target is critical to achieve the implosion velocity and zooming is not yet effective as the target has not significantly converged. CBET is effectively mitigated in all three case by 1\% bandwidth but this may not be the case for other LPI.  

Figure \ref{fig:ablation_pressure_cbet} d, e and f show the uniformity on target. It is notable that simulations with plasma show markedly higher RMS than illuminations of ideal spherical surfaces \cite{viala2024comparison}. This effect is further exacerbated by CBET. The smaller zooming beams tend to display higher RMS at the start which reduces as the target implodes, this can be used to evaluate when it is effective to switch between zooming stages (furthermore the literature also indicates that implosion sensitivity to asymmetries also reduces over time \cite{gopalaswamy2021using}). RMS<1\% is roughly the aim for a high performance implosion as shown by the horizontal black dashed line. Figure \ref{fig:ablation_pressure_cbet} e shows increased non-uniformity which is more drastic in the late stages and when CBET is not mitigated. This is thought to be caused by long density scale lengths which lead to deposition over an extended 3D volume, different from the 2D surface that these illumination configurations were optimized for. Furthermore, we have not included the important impact of target alignment and laser systems errors which, at the OMEGA Facility, increase RMS by $\sim 1\%$ \cite{viala2024comparison}. 

Figure \ref{fig:ablation_pressure_cbet} a, b and c demonstrate good agreement between ablation pressure evaluated at the ablation front (dashed lines) and that determined using Equation \ref{eqn:ablation_pressure_estimate} (solid lines and data-point markers) for various laser wavelengths and plasma conditions. Some of the data-point markers indicate higher ablation pressure with beams when compared to normal incidence rays (solid lines), this is unexpected and is caused by differences in the numerical methods applied in the radiation-hydrodynamics code MULTI compared to the inverse ray-tracing code IFRIIT. Only inverse bremsstrahlung and CBET are evaluated here but already show the effectiveness of the laser-plasma equivalence term. From this we will move to hydrodynamic equivalence.

\textcolor{\autocolor}{Figure \ref{fig:lpi_scaling} and \ref{fig:ablation_pressure_cbet}, and Table \ref{tab:absorptin_fractions} confirm our initial ansatz that LPI scale with Equation \ref{eqn:intensity_threshold}. CBET was the only LPI simulated while SRS and TPD were evaluated through their "threat" seen in Figure \ref{fig:lpi_scaling}. SRS is challenging to simulate but also thought to be critical for inertial fusion at ignition scales and beyond \cite{rosenberg2018origins,seaton2020laser}.}

Figure \ref{fig:hydro_scaling} shows key parameters for hydrodynamic equivalence for the "original" and the "change aspect" scaled implosion. Adiabat and implosion velocity can be closely matched for the two wavelengths while ablation pressure was changed due to LPI scaling and the aspect ratio has been changed to offset the impact. Figure \ref{fig:hydro_scaling}a shows the implosion adiabat. For the two implosions the pulse shape is specific to the target in order to produce shocks that introduce a similar level of entropy into the DT fuel. Despite this, at early times there is slightly different shock timing due to the different thicknesses of the shells but by peak velocity the accelerating shocks have traversed the shell leading to  close agreement for both minimum and mass averaged adiabat. Figure \ref{fig:hydro_scaling}b shows a close match for implosion velocity throughout, although, there is a slight difference in shock breakout ($t \approx 0.4$) due to different shell thicknesses. The difference diminishes until peak velocity.

Figure \ref{fig:hydro_scaling} c indicates a significant difference in IFAR until about $t \approx 0.65$ after which the two implosions have similar IFAR. The vertical dashed lines indicate the timing of the traditional metric for IFAR which is measured at a discrete time (when the ablation front has a radius 2/3 the initial inner radius of the shell which we shall call "time two-thirds"), this has proven to be a useful method for predicting implosion stability \cite{goncharov2014improving} when comparing implosions at a single wavelength. Relative to peak convergence the 527 nm implosion has a significantly earlier time two-thirds which is not surprising due to the thinner shell. The earlier time evaluation leads to a much higher $IFAR_{2/3}$ (as shown in Table \ref{tab:wavelength_scalings}). Whether the higher $IFAR_{2/3}$ leads to more hydrodynamic instability or the approximate equality in IFAR after $t \approx 0.65$ leads to similar stability is unclear. A possible experimental route to probe this question is raised in Section \ref{sec:testable}.

Figure \ref{fig:hydro_scaling} d shows similar pressure until the laser ramp ($t \approx 0.5$, see Figure \ref{fig:intensity_normalised}) where 351nm is capable of delivering significantly higher ablation pressure than 527nm. Notice how the higher IFAR is compensated by the lower ablation pressure leading to similar final IFAR after $t \approx 0.65$. The dotted vertical lines indicate the maximum ablation pressure according to Equation \ref{eqn:ablation_pressure_estimate} after which it is convergence/inertia, not ablation which drives the increasing pressure. Table \ref{tab:wavelength_scalings} indicates that a loss of areal density is likely the cause of lower burn fraction, lower gain and lower hotspot pressure.


\subsection{Systematic variation of hydrodynamic scaling parameters} \label{sec:alternatives}



The previous sections indicate that the terms (adiabat, IFAR, pressure, velocity, and $I \lambda^2$) cannot all be maintained when scaling implosions to different wavelengths. Table \ref{tab:wavelength_scalings} demonstrates this concept via systematic variation of the remaining scaling terms.

Table \ref{tab:wavelength_scalings} shows 8 implosions illuminated with normal incidence rays and 3 illuminated with the SG = 3.6, $R_b/R_t = 0.64$ (labelled as "original nz" where "nz" denotes "no zooming") using 3D ray-tracing without CBET. All simulations use 1D isotropic hydrodynamics.

First the "original" implosion at 351 nm is simulated at 527 nm with the same laser pulse and target and labelled "same pulse" (small modifications are made to the picket to match the "original" shock timing and adiabat). Compared to "original", the "same pulse" has lower ablation pressure and gain. Next a series of implosions with different laser pulses and targets are simulated to systematically vary the scaling terms to offset the lower ablation pressure and gain. These are labelled as "change LPI term" ($I \lambda^2$), "change velocity", "change adiabat", and "change aspect" (IFAR). Each simulation has lower gain and all except "change velocity" show increased sensitivity to at least one of the stability metrics (S, and/or $I \lambda^2$) when compared to the "original". There are 5 scaling parameters but only 4 simulations due to the link between pressure and $I \lambda^2$.

This compromise of scaling parameters is highlighted in yellow in Table \ref{tab:wavelength_scalings}. "change LPI term" increases the power of the laser to match the average pressure during the plateau. Hydrodynamically and in terms of performance it is the closest to the original but with a significant increase in $I_{15} \lambda_{351}^{\,2}$ it would suffer from more LPI. "change velocity" uses a lower power over a longer time to maintain $I_{15} \lambda_{351}^{\,2}$ but has lower implosion velocity and ablation pressure. It does not exceed the ignition velocity. It is worth noting that this is an indication of performance for all the implosion where $I_{15} \lambda_{351}^{\,2}$ is too high and insufficient laser energy is coupled to the target. "change adiabat" reduces the adiabat in an attempt to mitigate the lower ablation pressure, however this modification does not significantly increase the velocity and the implosion fails to achieve the ignition velocity. We have already investigated "change aspect" in Section \ref{sec:application} but this is the only one of the 4 systematic simulations that varies the target, the others only vary the wavelength and the laser pulse shape. 

"change aspect 6MJ" is added to highlight that it is possible to use the principles of hydrodynamic equivalence to increase the scale of any of the implosions maintaining the hydrodynamic properties. This can lead to increasing gain due to higher areal density \cite{atzeni2004physics}. Frequency multiplying the laser is generally inefficient so it is reasonable that a larger laser energy could be achieved for longer wavelengths of light. We note that this does not resolve underlying stability issues as demonstrated by similar IFAR and $I \lambda^2$ between "change aspect" and "change aspect 6MJ" given in Table \ref{tab:wavelength_scalings}. "change aspect (351 nm)" will be examined in Section \ref{sec:testable}.

The last 3 simulations, labelled as "nz" to denote no zooming, are added to Table \ref{tab:wavelength_scalings} to demonstrate that this relative comparison methodology is not constrained to normal incidence light. "original nz" is similar to the "original" implosion but without normal incidence a significant fraction of the laser energy misses the target as it implodes. This leads to a drop in performance but more interesting for this investigation is the change in scaling parameters, specifically $I_{15} \lambda_{351}^{\,2}$. "same pulse nz" sees a further drop in implosion velocity failing to reach the ignition threshold. "change aspect nz" demonstrates similar $I_{15} \lambda_{351}^{\,2}$ to "original nz" and similar hydrodynamics except $IFAR_{2/3}$. Overall this demonstrates that the theories being applied in this paper are not limited to normal incidence light and translate directly to illumination by beams.


\subsection{Testable hypothesis: Stability comparison of implosions at single wavelength facility} \label{sec:testable}
The previous sections scale implosions to different wavelengths and are aimed to be useful in the specification of future fusion energy facility. It does raise a testable hypothesis about the stability of implosions and whether IFAR evaluated at two thirds time is sufficient to evaluate stability or if a time integrated method is more appropriate. Figure \ref{fig:hydro_scaling} c shows $\mathrm{IFAR}_{2/3}$ evaluated at the dashed vertical lines shows nearly $1.9=31.0/16.7$ times difference (see Table \ref{tab:wavelength_scalings}) whereas the $\mathrm{IFAR}$ integrated from convergence time 0.7 to 0.9 shows only $1.3=16.5/13.1$ difference. To investigate which metric best evaluates hydrodynamic stability, it is possible to design implosions at a single wavelength which have similar integrated IFAR but different $\mathrm{IFAR}_{2/3}$.

"change aspect (351nm)" uses the original wavelength but switches to the aspect ratio scaled target and reduces the laser plateau power to match the original implosion velocity. This implosion is a close hydrodynamic proxy for "change aspect" at 527nm and so a comparison of stability between "original" and "change aspect (351nm)" will help to further refine (or validate) the stability metric S. "change aspect (351nm)" indicates a simple way to evaluate this hypothesis at current facilities (OMEGA laser \cite{boehly1997omega}). Rather than comparing two different wavelengths an implosion is selected (preferably quasi-stable $S \approx 1$, with minimal LPI and scaled to the SG5-650 phase plate) which can then be scaled up using the aspect ratio method (making the radius about $\approx 30\%$ bigger so appropriate for the SG5-850).

\subsection{Discussion}

This work is offered in evidence for a larger hypothesis that for each implosion at a longer wavelength there exists implosions at shorter wavelengths with greater stability and performance. This hypothesis is broadly accepted within the literature, hence the progress of indirect drive \cite{lindl1995development,miller2004national,miquel2016laser,zheng2016laser}, however there has been limited work to explain or understand something quite intuitive. With a rapidly expanding community looking at technologies for IFE we believe now is a critical time to lay the framework with which to investigate this hypothesis. For an inertial fusion reactor, implosion performance is not the only consideration but explicit and quantified comparison enables a more informed compromise alongside other demands \cite{ribeyre2025perspectives,koechner2006solid}.

Section \ref{sec:alternatives} shows a systematic study varying each of the scaling terms one by one in different implosions. All of the simulated implosion strategies at the longer wavelength show lower gain and all except "change velocity" show higher sensitivity to at least one of the stability metrics (S, and/or $I \lambda^2$). It could be interpolated from the evidence that any compromise between these strategies also results in reduced gain and stability. This is evidenced by "same pulse" which is essentially a compromise between "change LPI" and "change velocity".

It is a further step to say that for every point in parameter space (adiabat, IFAR, pressure, velocity, and $I \lambda^2$) for a longer wavelength, there exists an equivalent (or a set of equivalent) shorter wavelength implosions with higher gain and/or greater stability measured by $I \lambda^2$ or S.


This general hypothesis is evidenced by a single example but due to the generality of the laser-plasma and hydrodynamic scaling laws it is based on, it may also demonstrate applicability over a range of scales and implosion designs. Agreement to this hypothesis was demonstrated via a different method in Schmitt et al. \cite{schmitt2023importance2}.

When presenting a physics hypothesis it is also useful to consider its limits. The physics that breaks from hydrodynamic scaling or the laser-plasma scaling will also break from this approximation. For hydrodynamic equivalence there is the impact of high energy particles, laser microstructure (imprint), conduction, radiative transport and others \cite{nora2014theory}. For laser-plasma coupling there is the impact of high energy particles, the regime change from two-plasmon decay to SRS and others \cite{rosenberg2018origins,rosenberg2023hot}. Despite these limits, hydrodynamic scaling and laser-plasma scaling have proven useful in predicting behavior across orders of magnitude in size, wavelength and intensity; and it is expected that the theory of wavelength scaling implosions derived from this, can hold similar utility and generality.

Additional limits introduced in the wavelength scaling methodology, include the "change aspect" scaling of these implosions requires strong shocks without radiative precursors (which impact the adiabat) and the thin shell approximations, which both break down as we scale to significantly shorter wavelengths with thicker shells. Shorter wavelengths are still beneficial, up to a limit, (perhaps limited to the wavelengths used for indirect drive, due to the penetration depth and preheat of the radiation) but cannot necessarily be verified by a systematic set of implosions which each vary a single parameter. Instead, in the most simplistic limit, only a subset of the implosions may be demonstrated or fine tuning such as a larger number of smaller shocks/pulses may be required.

Given these limits, we can consider how the wavelength scaling and hypothesis apply to some concepts for next generation IFE technologies. Table \ref{tab:wavelength_scalings} indicates that zooming will follow this scaling as normal incidence rays is essentially perfect zooming.

Similarly Figure \ref{fig:ablation_pressure_cbet} and Table \ref{tab:absorptin_fractions} indicate that laser bandwidth may lead to a higher achievable ablation pressure at each laser wavelength but no relative change in the scaling $I \lambda^2$. But more evidence is needed, particularly in terms of measurements of ablation pressure and scattered light for lasers with different types of bandwidth, wavelengths and intensities.


Table \ref{tab:wavelength_scalings} shows a comparison of key features for several implosion designs and scaling methodologies. They are not claimed to be "optimised" as doing so requires a specific laser facility or risks traversing towards a hypothetical and over idealized design which has less relevance to current experiments and future facilities. These designs collect a series of features seen in high performance experiments and aims to be relevant into the near future with next-generation laser and target technologies.

As mentioned throughout the work these implosion evaluations are missing key degradations that are present in experiments including shape deformations, hydrodynamic instabilities and many LPI. However the work evaluates in detail key metrics which have been demonstrated in experiment to predict the onset and magnitude of these degradations. This follows precedent of enhanced predictive and relative comparison capabilities \cite{goncharov2014improving,gopalaswamy2024demonstration}, to the extent that it is possible to predict performance including these degradations but with direct drive implosion data limited to, at most, a few facilities and the extrapolation in scale and technologies the authors believe this would be misleading rather than informative. Instead we focus on comparative performance and degradation evaluations.

A particular focus of this work has been to change the target aspect ratio which could be mitigated through use of micro-structured targets (foams) to lower the density but maintain the aspect ratio \cite{zylstra2018variable}. This is a concept that is under investigation but is as yet unproven in experiments (the microstructure itself can seed instabilities).

\textcolor{\autocolor}{Figure \ref{fig:lpi_scaling} shows the implosions exceeding the limits of the LPI threshold to increasing LPI threat. We would expect an ICF implosion to be over the LPI threshold to some degree to maximize ablation pressure (as stated previously) but that is balanced against the reduced efficiency due to scattered light and preheat due to hot electrons. This is harder to quantify directly from the threshold and is linked to implosion design and kinetic physics. However the LPI threat as plot is empirically correlated to scattered light and hot electron generation with worse impacts at higher LPI threat values. Table \ref{tab:wavelength_scalings} shows higher performance for the "original" implosion when compared to the "original nz" comparison but also shows higher LPI risk in the $I_{15} \lambda_{351} ^2$ this is also visible in the LPI threat as evaluated in Figure \ref{fig:lpi_scaling}. Furthermore the evidence from early experiment and theoretical work does not suggest that the laser bandwidths being considered at these wavelengths will suppress SRS \cite{kang2025effects,kanstein2025experimental,masson2026speckle}. This means that SRS and hot electrons remain a significant threat and that we may have to design our implosions around it. This is not impossible but it highlights the importance of shorter wavelengths and questions the possibility of zooming/bandwidth to achieve high ablation pressures, >>100Mbars.}

\begin{acknowledgments}

We acknowledge support and funding from the CNRS, CEA, École Polytechnique, and CELIA.

This work was performed in the framework of the TARANIS project supported by the French government as part of France 2030 (AAP Réacteurs Nucléaires Innovants - \# DOS0237678/00)

This work was granted access to the HPC resources of TGCC under the Allocation No. 2025-A0190515693 and 2026-A0210515693 made by GENCI.

\end{acknowledgments}



\bibliography{aipsamp}

\end{document}

%% file: compare_implosions_table.tex
\begin{tabular}{|c|c|c|c|c|c|c|c|c|c|c|c|c|c|c|}
\makecell{Identifier} & \makecell{$\lambda$} & \makecell{$E_L$} & \makecell{Gain} & \makecell{$v_{imp}$} & \makecell{$\alpha_{min}$} & \makecell{$\alpha_{ave}$} & \makecell{$\mathrm{IFAR}_{2/3}$} & \makecell{S} & \makecell{$P_{abl}$} & \makecell{I} & \makecell{$I_{15} \lambda_{351} \! ^2$} & \makecell{CR} & \makecell{$\rho R$} & \makecell{$P_{max}$} \\
 & \makecell{(nm)} & \makecell{(MJ)} &  & \makecell{(km/s)} &  &  &  &  & \makecell{(Mbar)} & \makecell{(W/cm$^2$)} &  &  & \makecell{(g/cm$^{2}$)} & \makecell{(Tbar)} \\
\hline
original & 351 & 2.77 & 105 & \cellcolor{purple!15} 328 & \cellcolor{purple!15} 1.83 & \cellcolor{purple!15} 2.8 & \cellcolor{purple!15} 16.7 & \cellcolor{purple!15} 1.11 & \cellcolor{purple!15} 133 & 1.75e+15 & \cellcolor{purple!15} 1.75 & \cellcolor{purple!15} 16.9 & 1.42 & 5.29 \\
same pulse & 527 & 2.78 & 70.4 & \cellcolor{yellow!15} 288 & 1.81 & 2.53 & 15.9 & 1.04 & \cellcolor{yellow!15} 82.9 & 1.04e+15 & \cellcolor{yellow!15} 2.35 & 17.5 & 0.935 & 1.45 \\
change LPI scaling  & 527 & 3.52 & 84.4 & 326 & 2.02 & 2.85 & 16.6 & 1.14 & 110 & 1.48e+15 & \cellcolor{yellow!15} 3.34 & 16.7 & 1.38 & 4.76 \\
change velocity & 527 & 1.99 & 0.0279 & \cellcolor{yellow!15} 222 & 1.64 & 2.36 & \cellcolor{yellow!15} 12.0 & 1.28 & \cellcolor{yellow!15} 65.7 & 7.75e+14 & 1.75 & \cellcolor{yellow!15} 19.3 & 1.23 & 0.0412 \\
change adiabat & 527 & 1.94 & 0.0616 & \cellcolor{yellow!15} 219 & \cellcolor{yellow!15} 1.22 & \cellcolor{yellow!15} 1.78 & \cellcolor{yellow!15} 13.2 & \cellcolor{yellow!15} 0.856 & \cellcolor{yellow!15} 66.1 & 7.81e+14 & 1.76 & \cellcolor{yellow!15} 21.1 & 1.54 & 0.0619 \\
change aspect & 527 & 2.62 & 44.1 & 326 & 1.97 & 2.75 & \cellcolor{yellow!15} 31.0 & \cellcolor{yellow!15} 0.586 & \cellcolor{yellow!15} 66.5 & 7.94e+14 & 1.79 & \cellcolor{yellow!15} 19.2 & 0.735 & 0.640 \\
change aspect 6MJ & 527 & 5.25 & 89.7 & 318 & 1.99 & 2.73 & \cellcolor{yellow!15} 29.4 & \cellcolor{yellow!15} 0.613 & \cellcolor{yellow!15} 65.7 & 7.88e+14 & 1.78 & \cellcolor{yellow!15} 18.8 & 1.12 & 1.83 \\
change aspect (351nm) & 351 & 2.07 & 50.6 & 320 & 1.77 & 2.62 & \cellcolor{yellow!15} 31.6 & \cellcolor{yellow!15} 0.546 & \cellcolor{yellow!15} 70.1 & 7.93e+14 & \cellcolor{yellow!15} 0.793 & \cellcolor{yellow!15} 19.8 & 0.733 & 0.592 \\
original nz & 351 & 2.77 & 76.8 & \cellcolor{purple!15} 304 & \cellcolor{purple!15} 1.66 & \cellcolor{purple!15} 2.85 & \cellcolor{purple!15} 16.1 & \cellcolor{purple!15} 1.17 & \cellcolor{purple!15} 85.2 & 1.05e+15 & \cellcolor{purple!15} 1.05 & \cellcolor{purple!15} 16.8 & 1.01 & 1.83 \\
same pulse nz & 527 & 2.78 & 0.150 & \cellcolor{yellow!15} 266 & 1.48 & 2.72 & 15.4 & 1.17 & \cellcolor{yellow!15} 59.7 & 7.12e+14 & \cellcolor{yellow!15} 1.61 & 16.9 & 1.14 & 0.0633 \\
change aspect nz & 527 & 2.62 & 4.78 & 302 & 1.64 & 2.36 & \cellcolor{yellow!15} 30.9 & \cellcolor{yellow!15} 0.496 & \cellcolor{yellow!15} 40.4 & 4.45e+14 & 1.00 & \cellcolor{yellow!15} 19.7 & 0.718 & 0.122 \\
\end{tabular}